\documentclass[
 reprint,
 amsmath,amssymb,
 aps,
prab,
]{revtex4-2}

\usepackage{amssymb}
\usepackage{amsmath}

\usepackage{graphicx}
\usepackage{subfigure}
\usepackage{siunitx}
\usepackage{xcolor}
\usepackage{comment}

\usepackage{lineno}

\begin{document}

\newcommand{\draftnote}[2]{}



\title{Design of a Beam Spreader for a Multi-User High-Power X-Ray Free-Electron Laser with Flexible Time Structure}

\author{Andrew T.~Potter}
\email{andrew.potter@diamond.ac.uk}
\affiliation{%
The Cockcroft Institute, Warrington, United Kingdom
}%
\altaffiliation[Now at ]{Diamond Light Source, Oxfordshire, United Kingdom}

\author{Alexander D.~Brynes}%
\author{David J.~Dunning}%
\author{Frank Jackson}%
\author{Peter H.~Williams}%
\affiliation{%
 STFC Daresbury Laboratory, Warringon, United Kingdom
}%
\altaffiliation[Also at ]{The Cockcroft Institute, Warrington, United Kingdom}

\author{Andrzej Wolski}
\affiliation{%
 University of Liverpool, Liverpool, United Kingdom
}%
\altaffiliation[Also at ]{The Cockcroft Institute, Warrington, United Kingdom}

\begin{abstract}
Beam spreaders in high-power X-ray free-electron lasers are key systems for facility operation and performance: they must deliver high-energy electron bunches from the linac to several undulator lines with variable distribution and timing patterns, without degradation of beam quality. Careful design is required to ensure that beam dynamics effects such as chromaticity, nonlinear dispersion and coherent synchrotron radiation do not dilute transverse or longitudinal emittance to an extent that impacts FEL performance. Technical and practical constraints on individual components and overall layout also need to be respected.  We present the design of a beam spreader for a proposed UK X-ray FEL, and discuss the strategies and techniques that have been developed to ensure that the system will satisfy a range of challenging performance specifications. The design incorporates a novel capability to provide two colour mode operation with user defined timing delay.
\end{abstract}


\maketitle

\noindent
\draftnote{blue}{
Blue italic text outlines sections that have been written (in draft form).
}

\noindent
\draftnote{red}{
Red italic text outlines sections that still need to be written.
To do list:
\begin{enumerate}
\item (Done) Frank to add paragraphs on beam spreaders in PAL XFEL and SwissFEL.
\item (Done) Alex to add paragraph on laser heater.
\item (Done) Andrew to provide information/notes for section on bunch tracking.
\item (Done) Andrew to add section on CSR model (provide notes for Andy to add to paper).
\item (Done) Andrew to post inkscape source file for Figure 6; Andy to add arrows to show kick on deflected bunches.
\item (Done) Peter to check nomenclature for FELs 2/2b (or 2a/2b).
\item (Done) Add conclusions.
\item (Done) Andy to distribute paper on CSR mitigation; and add reference.
\end{enumerate}
}

\section{Introduction}

\noindent
\draftnote{blue}{
Outline the importance of XFELs for research in a range of scientific fields.
}

X-ray free-electron lasers (XFELs) are state-of-the-art electron accelerator facilities
enabling studies in a wide range of scientific and engineering research areas \cite{Seddon_2017}.  The unique 
opportunities that they offer include the possibility of ultra-fast (femtosecond scale)
imaging of molecular and atomic dynamical processes (for example, \cite{ZENG2022929, doi:10.1126/science.aac6257, Rudenko2017, doi:10.1126/science.1261747}).  Such capabilities depend on
precise control not just of the photon beams, but also of the electron beams used
to generate the X-rays in magnetic undulators.  Typically, for studies of molecular
dynamics, pump-probe experiments are carried out in which an initial (pump) pulse of
radiation initiates a process and the system is imaged a short time later by a
second (probe) pulse. The use of lasers to provide the pump pulse is
well-established
\cite{Koliyadu:yi5123, Fukuzawa01012020, 10.1063/5.0016414, Lemke2017, doi:10.1126/sciadv.abj8552},
but the possibility to generate both pump and probe pulses from
an FEL allows the exploration of new parameter regimes with pump pulse photon energies far higher than can be achieved with current laser technology.  While XFELs
are, in principle, capable of delivering X-ray pulses with properties suitable for
such experiments, the significant investment required to construct, operate and
maintain these facilities makes it imperative to provide the flexibility to serve
a wide user community with a range of specific requirements.  Continued progress
in the development of accelerator and X-ray technology means that it is possible
to consider new techniques and new approaches to the design of accelerator
systems capable of providing the flexibility needed to deliver a wide range of different
photon beam parameters and operating modes.

Another important requirement for an XFEL is the possibility to serve a number of
user experiments simultaneously, with the capability to vary the photon beam
parameters for each experiment without affecting other experiments that may be in
progress.  A key section of the XFEL in this regard is the beam spreader that
accepts the high-energy beam from the linac and delivers separate bunches to a
number of different user beamlines: closely-spaced bunches need to be directed to 
different transport lines while maintaining the highly-demanding beam quality
needed for stable generation of X-rays.  This places tight constraints on the
design of the electron beamlines to minimise the effects of incoherent and
coherent synchrotron radiation, nonlinear dynamics associated with the magnets
used to steer and focus the beams, and effects from wakefields and various alignment 
and tuning errors in beamline components.

In this paper, we outline the design of a beam spreader that has been developed
as part of a `conceptual design and options analysis' \cite{cdoa1, cdoa2} for a possible future
UK XFEL.  The general requirements that have been identified for a UK XFEL \cite{UKXFELScienceCase2026} are
presented in section~\ref{ukxfelrequirements}, with a focus on those requirements
affecting the design of the beam spreader.  In section~\ref{xfelbeamspreadersreview}
we briefly review the designs of beam spreaders in existing XFEL facilities.  Then,
in section~\ref{ukxfelspreaderoutline} we outline the general philosophy and
approach taken to the design of a beam spreader for a UK XFEL, provide an overview of 
the structure and main features, and describe the process used for optimizing the
optics.  Different operational modes, in particular two-colour and
X-ray-pump--X-ray-probe operation, are discussed in section~\ref{sec:operationmodes}.
The components used to direct individual bunches to different beamlines play a
critical role in the performance of a beam spreader; the technologies currently
proposed for UK XFEL are discussed in section~\ref{sec:separationtechnologies}.
The preservation of beam quality as bunches are transported through the spreader has
been assessed in tracking studies: some results are presented in 
section~\ref{sec:trackingstudies}.  Finally, section~\ref{sec:conclusions} gives a
summary and some conclusions.

\subsection{The UK XFEL \label{ukxfelrequirements}}

\draftnote{blue}{
\begin{itemize}
\item Summarise the main requirements/specifications, with reference to the science case [reference]:
\begin{itemize}
\item Ability to operate several beamlines simultaneously.
\item High repetition rate (and CW?)
\item Achieving specified goals for photon energy, peak power, pulse energy, polarisation etc.
\item Flexibility in time structure (at different end stations).
\item Ability to work in `special' modes of operation, including two-colour modes (with variable timing between pulses).
\end{itemize}
\item Outline the current status: the CDOA.
\item Emphasise the new features/capabilities that the UK XFEL should have, compared to existing facilities.
\end{itemize}
}


The UK XFEL project seeks to deliver next‑generation capabilities by combining exceptional X‑ray pulse properties with `synchrotron‑like' throughput. Today’s XFELs typically support up to three simultaneous FEL user beamlines, with repetition rates progressing from $\sim$\SI{100}{\hertz} in first‑generation machines to thousands of pulses per second at European XFEL, to MHz operation at LCLS‑II and SHINE. The next‑generation conceptual design \cite{cdoa1}, which can be realised through either a new facility or major upgrades to existing machines, combines MHz repetition rate with the capacity to serve on the order of ten FEL user beamlines in parallel. Together with other advances in accelerator, laser, and end-station technology, this will enable a step‑change in overall experimental throughput.

\begin{figure*}[t!]
	\begin{center}
		\includegraphics[width=\textwidth]{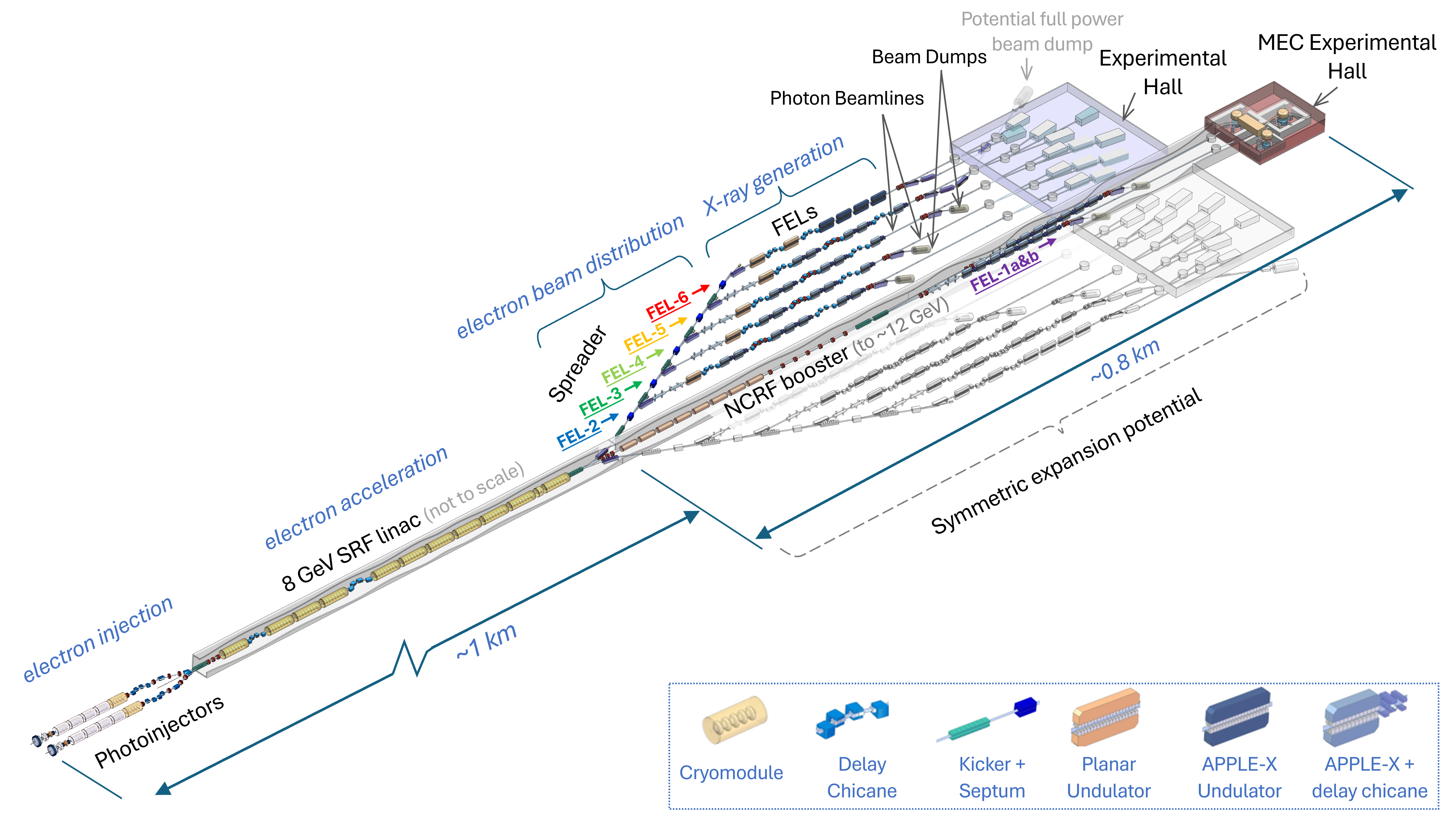}
		\caption{Schematic of the conceptual design of the UK XFEL facility \cite{cdoa1}.} \label{fig:layout_full}
	\end{center}
\end{figure*}

The wide range of user requirements in terms of photon energies and FEL pulse durations places constraints on the design of the facility. X-ray beam properties and capabilities considered essential for UK XFEL included the following: photon energies ranging from \SI{0.1} to \SI{45}{\kilo\electronvolt}, with pulse durations ranging from $\sim$\SI{100}{\atto\s} to \SI{100}{\femto\s}; transform-limited operation below \SI{20}{\kilo\electronvolt}; high pulse energy for 5-\SI{45}{\kilo\electronvolt} photons; $<$\SI{1}{\femto\s} synchronization/timing with external lasers; and widely separated, multi-colour X-rays to at least one end station produced by combining the outputs from two FELs. Given that not all of these demands can be achieved using a single FEL scheme, the UK XFEL has a scalable number of undulator lines (up to seven in its first stage, with the potential to extend to twelve or more) operating in different FEL modes (with two lines, FEL-2 and FEL-2S designed for X-ray-pump--X-ray-probe operation). Figure \ref{fig:layout_full} shows a schematic of the UK XFEL design. 

Since different FEL schemes place different requirements on the drive electron bunch in terms of peak current, slice energy spread and emittance, two photoinjector lines were considered necessary for the UK XFEL in order to produce bunches of different charges. Both photoinjectors are designed to generate high-brightness electron bunches and to accelerate them up to $\approx$\SI{100}{\mega\electronvolt} before they are delivered to a common accelerating section consisting of superconducting RF cavities and two five-dipole bunch compressor chicanes. The five-dipole chicane design, which enables mitigation of the detrimental effect of coherent synchrotron radiation (CSR) during the bunch compression process, was chosen in order to preserve the low slice emittance produced by each photoinjector \cite{Khan:5Bend2022}. Optimization studies of the photoinjectors and main linac section have demonstrated the feasibility of producing bunches of \SI{150}{\pico\coulomb} at \SI{8}{\giga\electronvolt} with a core slice emittance of \SI{300}{\nano\metre\radian} and a core slice energy spread of \SI{0.03}{\percent} \cite{Davut:UKXFEL2025}.

Following the main linac, the beam spreader transports bunches to the FEL beamlines.  Key requirements for the beam spreader include the ability to deliver bunches in any specified sequence to any set of beamlines, and the preservation of the high beam quality necessary for FEL operation.  The design of the beam spreader must include features that minimize increases in beam transverse and longitudinal emittance that can come from a range of effects, including coherent synchrotron radiation, chromaticity and higher-order dispersion. 

\subsection{Beam spreaders for high-power XFELs \label{xfelbeamspreadersreview}}

\draftnote{blue}{
\begin{itemize}
\item Outline beam spreader main functions and requirements:
\begin{itemize}
\item Need to transport bunches to different beamlines while preserving beam quality and stability (transverse and longitudinal emittance, bunch length, transverse and longitudinal jitter...)
\item Ability to meet requirements for different bunch time structures at different beamlines in simultaneous operation.
\item Need for a compact (low-cost!) design.
\end{itemize}
\item Outline the main challenges:
\begin{itemize}
\item Minimising ISR, CSR and wakefield effects.
\item Minimising effects from higher-order optics (second-order dispersion etc.)
\item Achieving sufficient energy bandwidth.
\item Fast separation of closely-spaced bunches (to deliver variable bunch patterns to different beamlines).
\item Low sensitivity to errors (alignment, magnet strengths...)
\end{itemize}
\end{itemize}
}

The main purpose of a beam spreader in any high-energy XFEL is to transport
bunches of electrons from the main linac to the undulators that generate
the X-rays for users of the facility.  XFELs generally have a number of
undulator beamlines to allow simultaneous operation for different
experiments; undulators are often optimised for particular photon
parameters.  Efficient production of X-rays depends critically on the
quality of the electron beam with key parameters including the bunch
charge and bunch length (determining the peak current), the energy
spread and the transverse emittance.  The timing pattern of the arrival
of bunches and the beam stability are also important.

For short, high-charge electron bunches with energy in the range of
several GeV, several effects in any beam transport system can easily
degrade beam quality and stability.  Important effects include the
emission of incoherent synchrotron radiation (ISR) and coherent synchrotron
radiation (CSR) in dipole magnets: ISR can lead to dilution of transverse and 
longitudinal emittance; CSR can drive microbunching and other beam 
instabilities.  Dispersion from dipoles can lead to bunch lengthening and 
dilution of transverse emittance.  Nonlinear dynamics from higher-order 
magnetic multipole components in dipole and quadrupole magnets may also result
in increases in emittance.  Magnet field strength and alignment errors can
lead to changes in the phase space distribution and beam trajectory that
can adversely impact the generation of X-rays in the undulators.
Finally, jitter in the components used to separate long trains of bunches and
direct individual bunches (or short bunch trains) to different
undulators can introduce bunch-by-bunch variations, including 
in the bunch trajectories.

Effects from synchrotron radiation and dispersion can be minimised by
appropriate design of the beamline.  Emittance dilution and trajectory deviations
from errors in magnetic field strengths and magnet alignment will always need
to be addressed by careful tuning during machine operation; but the
sensitivity of the beam to such errors can be minimised by appropriate
beamline design.  Impacts from higher-order multipole components and
from the performance of beam separators can be minimised by suitable
choices of the type of component and the appropriate parameter
specifications.  For example, beam separators based on stripline kickers
place strong demands on the pulse timing, pulse amplitude stability
and `ripple' from the high-power pulsers used to drive the
striplines; the use of transverse deflecting RF cavities (TDCs) may
have advantages in terms of kick stability depending on the RF
technology and the design of the separate components.

Finally, another important consideration in any accelerator project,
but of particular concern for facilities on the scale of an X-ray FEL,
is the need to keep beamline lengths and costs within limits (and often
minimised as far as possible) to meet constraints from the proposed
site and budget.  For the beam spreader, as for many of the other systems
in an XFEL, there is generally some tension between optimisation of the
design for high flexibility and good performance, and the reduction
of size and costs.

The complexity of the system requirements, the number of effects that
threaten to impact machine performance and the range of design options
for different subsystems and components means that many different
approaches and solutions can be considered for the beam spreader in any XFEL.  The
final design will be strongly influenced by the design of other systems
(including the particle source, linac and undulators).  This leads to
some variety in the features of beam spreaders in existing XFELs, and
means that there is considerable scope for further development of design
strategies and techniques for future projects.

\draftnote{blue}
{
\begin{itemize}
\item Overview of designs/solutions for existing facilities (compare and contrast):
\begin{itemize}
\item EuXFEL
\item LCLS2/LCLSX
\item SHINE
\item PAL XFEL
\item SACLA
\item SwissFEL
\end{itemize}
Briefly mention the distinguishing features, and how the different designs address the main challenges: number of beamlines, electron beam properties (energy, bunch charge, repetition rate, bunch length), photon properties, spreader footprint, bunch separation technologies (magnetic kickers or deflecting cavities...)
\end{itemize}
}

The full capabilities of the spreader design presented here for UK XFEL are not currently provided by any of the existing facilities or by designs for other future facilities. A short review of beam spreaders in some significant facilities was presented in \cite{Angal-KalininDeepa2017Bdis}. 
Existing machines generally have no more than three separate FEL lines. Bending sections are commonly based on double-achromat structures; the current UK XFEL design uses arcs based on triple-bend achromats, which allows greater flexibility in optimising the optics to preserve beam quality, in particular, by minimizing higher-order dispersion and mitigating effects of coherent synchrotron radiation.  Deflection of bunches towards different FEL lines is usually achieved in existing machines using fast kickers: in the UK XFEL, RF transverse deflecting cavities will be used at least at some points of the beamline to allow bunches with very small longitudinal separation (of order a few nanoseconds) to be directed to different FEL lines.


SACLA is perhaps the existing X-ray FEL in which the beam spreader most closely resembles the footprint and functionality of the design presented here for the UK XFEL. SACLA currently includes three separate undulator lines, though there are plans to add a further two.  The use of two separate electron sources provides the ability to deliver hard and soft X-ray pulses to a single sample \cite{Tono:xa5015}. Fast kicker magnets and septa are used to direct electron bunches from the main linac to each of the FEL lines. In initial operation of SACLA, CSR in a bending section (dogleg) in one beamline limited operation until the section was redesigned \cite{app7060604}: this highlights the importance of paying close attention to CSR effects at an early stage of design work.  

The European XFEL has three separate undulators, although two undulators share the same electron beamline. For operation of the downstream FEL in the shared beamline, bunches are kicked transversely before entering the upstream FEL undulator, so that they follow an oscillating trajectory that suppresses lasing; the kick is then cancelled as bunches exit the upstream undulator, so that they enter the downstream undulator along a straight trajectory that allows them to lase. The beam spreader uses sextupoles and octupoles to correct higher-order chromatic terms \cite{balandin2011}. The overall length of the spreader is around \SI{300}{\metre}, driven by the high beam energy and the distances required to separate high-energy beams using small deflection angles \cite{decking2008}. 

The design of the LCLS-II beam spreader \cite{beukers2019} allows bunches from normal conducting and superconducting linacs to be delivered to hard and soft X-ray FEL undulators.  Magnetic kickers and septa are used to direct bunches to different undulators. Bunches have a longitudinal separation of \SI{1.1}{\micro\second}, which is sufficient for the kickers to provide bunch-by-bunch deflection capability \cite{beukers2019}. To mitigate CSR effects, the spreader lines are achromatic and isochronous to first order \cite{nosochkov2016}. Tracking studies at the design stage suggested that there would be significant emittance growth under conditions with large energy chirp; to mitigate the emittance dilution, additional weak chicanes were included adjacent to the dipoles to cancel the local $R_{56}$ term created within the dipoles.

At SHINE up to 6 undulator lines are envisioned \cite{liu-linac2022-tu1aa05}; for the first machine phase, 2 lines have been constructed and will be commissioned \cite{liu-ipac2026-tuo2m03}. Deflection of bunches to different lines is achieved using fast vertical kickers with a DC Lambertson septum. To minimize CSR-induced emittance growth, the beamline design uses a symmetric lattice implementing an `optics balance' method \cite{chen2022designcommissioningbeamdistribution}.

Other operating XFELs include PAL-XFEL and SwissFEL which both currently have two undulator lines at different beam energies. SwissFEL has a `double-bunch' capability (by configuration of the photoinjector laser) to allow simultaneous operation of both lines at 100\,Hz. A switchyard including a fast kicker magnet and a Lamberston septum deflects one of the two bunches into an arc towards one undulator, while the other bunch continues undeflected to the second undulator. The arc contains a non-isochronous TBA and DBA section designed to minimise CSR kicks. Sextupoles are used to minimise chromatic effects. The arc optics have recently been reconfigured to minimise CSR effects over the entire accelerator lattice, including the upstream bunch compressor chicane. PAL-XFEL has a switchyard (beam spreader) relatively early in the beam transport to each undulator; as in SwissFEL, one undulator lies on a deflected beam path. The PAL-XFEL switchyard is upstream of the final bunch compression chicanes and final acceleration section and includes a kicker and septum that deflect bunches into a dogleg consisting of two double bend achromats.

\section{Beam spreader design for UK XFEL \label{ukxfelspreaderoutline}}

\subsection{Design philosophy and constraints}

\draftnote{blue}{
\begin{itemize}
\item Design philosophy: `modular' structure for simplicity and (design stage) flexibility.  This is made possible by the fact that in the `diagonal wedge' layout, all the beamlines have similar geometry.  Allows rapid assessment of different layout options; but does not necessarily lead to the most highly optimised solution for a particular layout (each `module' must be independently closed/matched).
\end{itemize}
}

In the initial stages of an accelerator project, there is often a
need to explore a wide range of beamline layouts, comparing different options
in terms of physics performance and technical and engineering feasibility
and costs.  To facilitate this process for the UK XFEL, studies for the
beam spreader adopted a modular approach, starting with the
identification of a number of separate functional units for which
self-contained designs could be developed.  The specification of standard
values for the lattice functions at the entrance and exit of each unit
made it possible to vary the number and order of modular units, allowing
lattice designs for  different footprints to be readily constructed and
modelled.  Identified functional units include, for example, lattice cells
for straight beam transport, arc cells for curved sections of beamline, and
matching sections between straight and curved sections.  The different units
are described in more detail in section~\ref{section:overviewoffeatures}.

While the modular design approach has the benefit of allowing rapid
comparison of different layout options, the drawback is that it does
not necessarily lead to the optimum design in terms either of
accelerator (and FEL) performance, or of size and cost.  The requirement
for the optical functions at the entrance and exit of each modular
unit to match some specified standard values imposes constraints that
can, in principle, be relaxed in the final design stage.  Relaxing
these constraints would limit the flexibility for re-ordering modules to
produce different layouts, but will offer the possibility for further
optimisation of the overall performance and reduction of both the number of
components needed for the beam spreader and its overall scale. At the 
conceptual design stage, however, the flexibility provided by a modular
approach is a strong advantage.

\draftnote{blue}{
\begin{itemize}
\item Briefly outline main constraints for each `module': avoiding component overlaps, realistic magnet strengths, transverse optics, longitudinal dynamics (R56), higher-order effects (second and third-order dispersion), strategy for minimising radiation (ISR and CSR) effects in the arcs.
\end{itemize}
}

For all sections of the beam spreader, constraints on the design include the need to limit the beta functions to reasonable maximum and minimum values (to avoid high chromaticity and to reduce sensitivity to field errors), and the need to keep magnet strengths within realistic limits while minimizing the number of different `styles' of magnets (in terms, for example, of length and aperture).  To maintain the longitudinal profile of bunches as they pass through bending sections, it is important to design the optics for zero linear (and low higher-order) longitudinal dispersion. ISR and CSR in bending magnets can lead to emittance growth: CSR is of concern in the beam spreaders in many XFELs because of the need for short, high-charge bunches, and the UK XFEL is no exception.  CSR can be mitigated by limiting the bending radius of dipole magnets, though this can make it more challenging to achieve sufficient separation between beamlines within reasonable distances.  Using multiple bending magnets in arc sections with appropriate phase advance between dipoles is another useful strategy for mitigating CSR effects, since it allows the CSR kicks to be cancelled between successive dipoles: this is discussed further in the following sections.

Both CSR and longitudinal space charge degrade bunch quality in long, dispersive beamlines by driving the microbunching instability (MBI) \cite{NIMA.528.1-2.355,NIMA.483.1-2.516,NIMA.528.1-2.355,PhysRevSTAB.11.034401,PhysRevSTAB.5.064401,PhysRevSTAB.5.074401}.  MBI can increase the beam slice energy spread and introduce modulations in the current profile \cite{PhysRevSTAB.18.030704,SciRep.10.5059,PhysRevAccelBeams.23.104401}, leading to reduced FEL pulse energy and a broadening of the spectral width of the radiation \cite{PhysRevAccelBeams.19.050701,PhysRevAccelBeams.22.080702}.
Simulations of the UK XFEL injector and linac suggest that some measures to mitigate MBI will be necessary \cite{Davut:UKXFEL2025,Dixon:UKXFEL2026}.
The standard method of damping MBI adopted by many FEL facilities is to increase the uncorrelated energy spread of the bunch in the injector by a small amount, using a laser heater \cite{NIMA.528.1-2.355,PhysRevSTAB.13.020703,NIMA.843.39,PhysRevSTAB.17.120705}; however, the stringent requirements for driving a hard X-ray FEL have led to the exploration of alternative methods for MBI suppression \cite{PhysRevLett.111.054801,PhysRevAccelBeams.23.014403,NIMA.1050.168145,NIMA.1048.167968,NewJPhys.22.083053}. 
Drive bunches for FELs are particularly susceptible to this instability, owing to their high peak current and low energy spread, and the effects of MBI can be either exacerbated or mitigated in the spreader by controlling the transverse or longitudinal beam optics. 
Experiments have demonstrated that either imposing a non-zero overall $R_{56}$ in the spreader, or adjusting the transverse beam optics in the line, can increase the effect of longitudinal or transverse Landau damping, respectively, and mitigate the cumulative effect of MBI \cite{PhysRevAccelBeams.23.110703,PhysRevAccelBeams.27.074402}.
Care must be taken during the spreader design phase, however, to ensure that any beam optics-based approaches to MBI suppression are consistent with overall constraints on the design, such as the control of linear and nonlinear optics and the cancellation of CSR kicks in the achromats (see section \ref{section:overviewoffeatures}). The UK XFEL design does not currently include a laser heater, but this remains an option in case other (optics based) mitigation strategies might not be sufficient.

\subsection{Overview of structure and main features\label{section:overviewoffeatures}}
\draftnote{blue}{
\begin{itemize}
\item Footprint: number of beamlines, beamline separation, beamline length etc.
\item List the different lattice `modules' and explain the function of each:
\begin{itemize}
    \item FODO for straight transport (e.g.~through undulator sections).
    \item Kicker/Septa Arc (KSA) to provide the initial bend for bunches following a curved trajectory at a separation point.
    \item Kicker/Septa Straight (KSS) for the bunches that follow a straight trajectory through the separation point.
    \item RF Deflector and Septa Arc (RFA): similar to the KSA, but using an RF deflector in place of magnetic kickers to provide the initial transverse separation.
    \item RF Deflector Straight (RFS), for bunches that follow a straight trajectory through the RF deflector (at the zero-crossing: there needs to be a second, downstream RF deflector to cancel the head-tail kick from first deflector).
    \item Variable Path Length Adjuster (VPLA), an adjustable chicane to control the timing of bunches for the two-colour mode.
    \item Various matching sections, to connect different modules together.
\end{itemize}
\end{itemize}
}

\begin{figure*}[t]
	\begin{center}
		\includegraphics[width=0.8\textwidth]{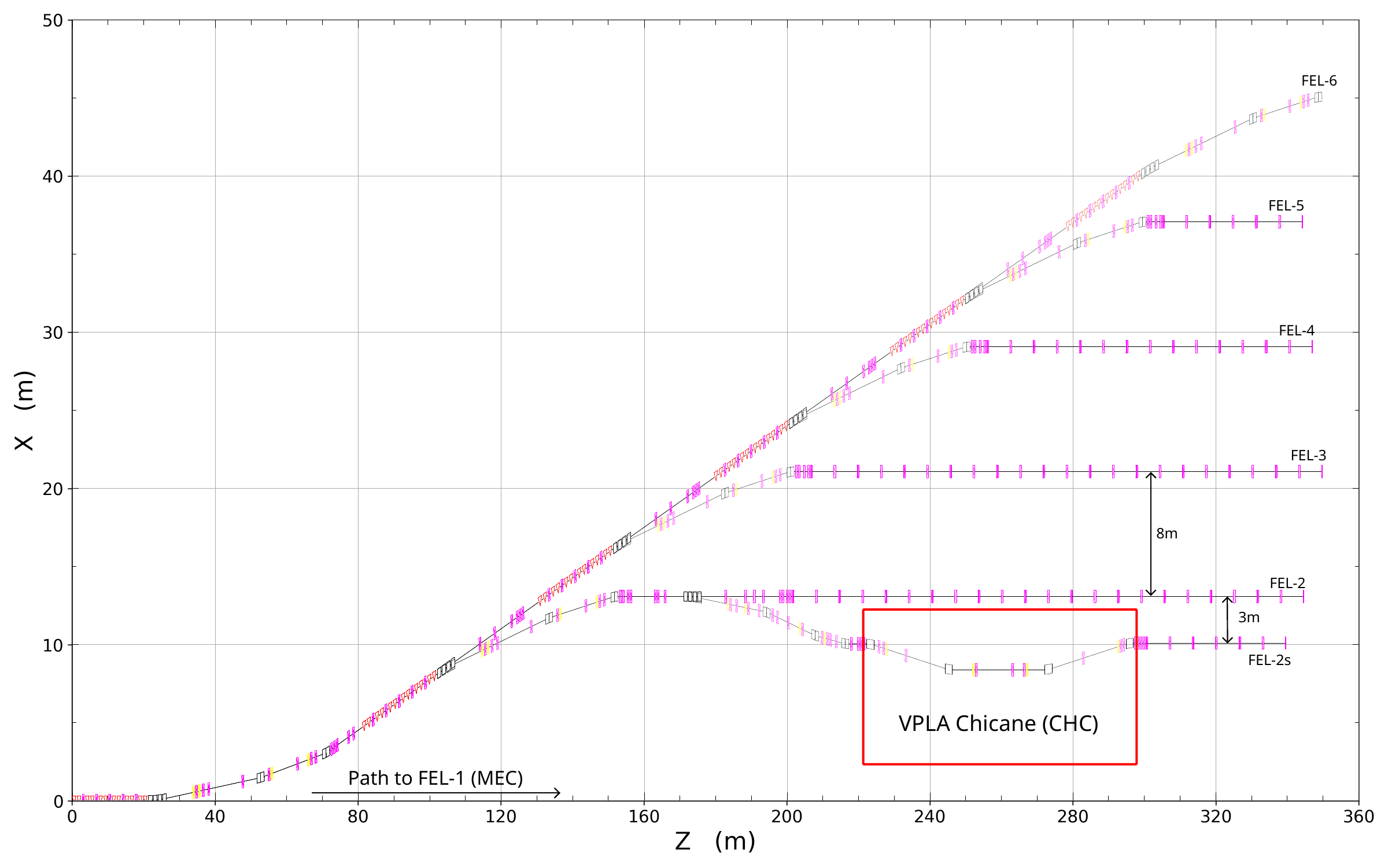}
		\caption{Layout of the first stage beam spreader of the UK XFEL.} \label{beamspreaderlayout}
	\end{center}
\end{figure*}

The layout of the design presented in this paper for the UK XFEL beam spreader is shown in Fig.\,\ref{beamspreaderlayout}.  The design includes seven parallel FEL lines; the transverse separation between adjacent FEL lines is \SI{8}{\metre} except for FEL-2 and FEL-2S where the separation is \SI{3}{\metre} to allow combining FEL pulses from two beamlines onto a single target. Note that there is a straight-ahead line from the main linac (FEL-1, not shown in this layout): the absence of bending in this line will allow for transport of very high charge bunches without concern for CSR effects.  The layout may be `mirrored' about FEL-1 to provide capacity for additional beamlines.  Alternatively, additional capacity may be provided by extending the main diagonal path (leading to FEL-6) and adding branches as necessary.

\paragraph{Straight sections (FODO cells)}
Straight sections along the main diagonal path consist of 90$^\circ$ FODO cells. In the undulators, the spacing between quadrupoles is \SI{6}{\metre} to allow room for the undulator modules.

\paragraph{Kicker--septum--arc right/left (KSAR/KSAL)}
To direct bunches to a selected beamline, a series of twelve fast kicker magnets are used, with each kicker providing a horizontal deflection of \SI{0.1}{\milli\radian}.  To provide focusing, the kickers are interleaved with five quadrupoles (two kickers between each pair of quadrupoles); the quadrupoles also act to increase the deflection of bunches passing off-centre through the quadrupoles.  Following the kickers, the bunches enter a sequence of four septum magnets: the deflection from the kickers provides a transverse (horizontal) separation of approximately \SI{15}{\milli\metre} between deflected and undeflected bunches at the entrance to the first septum magnet (allowing sufficient clearance from the septum blade for bunches along each trajectory).  Each septum magnet has a length of \SI{1}{\metre}; the trajectory within the septum field is slightly longer for deflected bunches because of the angle of the trajectory.  The total bending angle from the four septa is close to \SI{50}{\milli\radian}; a long drift following the final septum leads to a transverse separation between deflected and undeflected bunches of around \SI{0.4}{\metre} before the first quadrupoles in each beamline (which are longitudinally offset to avoid any physical overlap).

Bunches that are not deflected by the kickers continue along a straight path towards other beamlines.  Deflected bunches enter an arc section with two dipole magnets: the septa and dioles form a triple-bend achromat structure, with the four septa acting as the first bend.

\begin{figure}[t]
	\begin{center}
		\includegraphics[width=0.98\columnwidth, trim={0pt, 0pt, 0pt, 0pt}, clip]{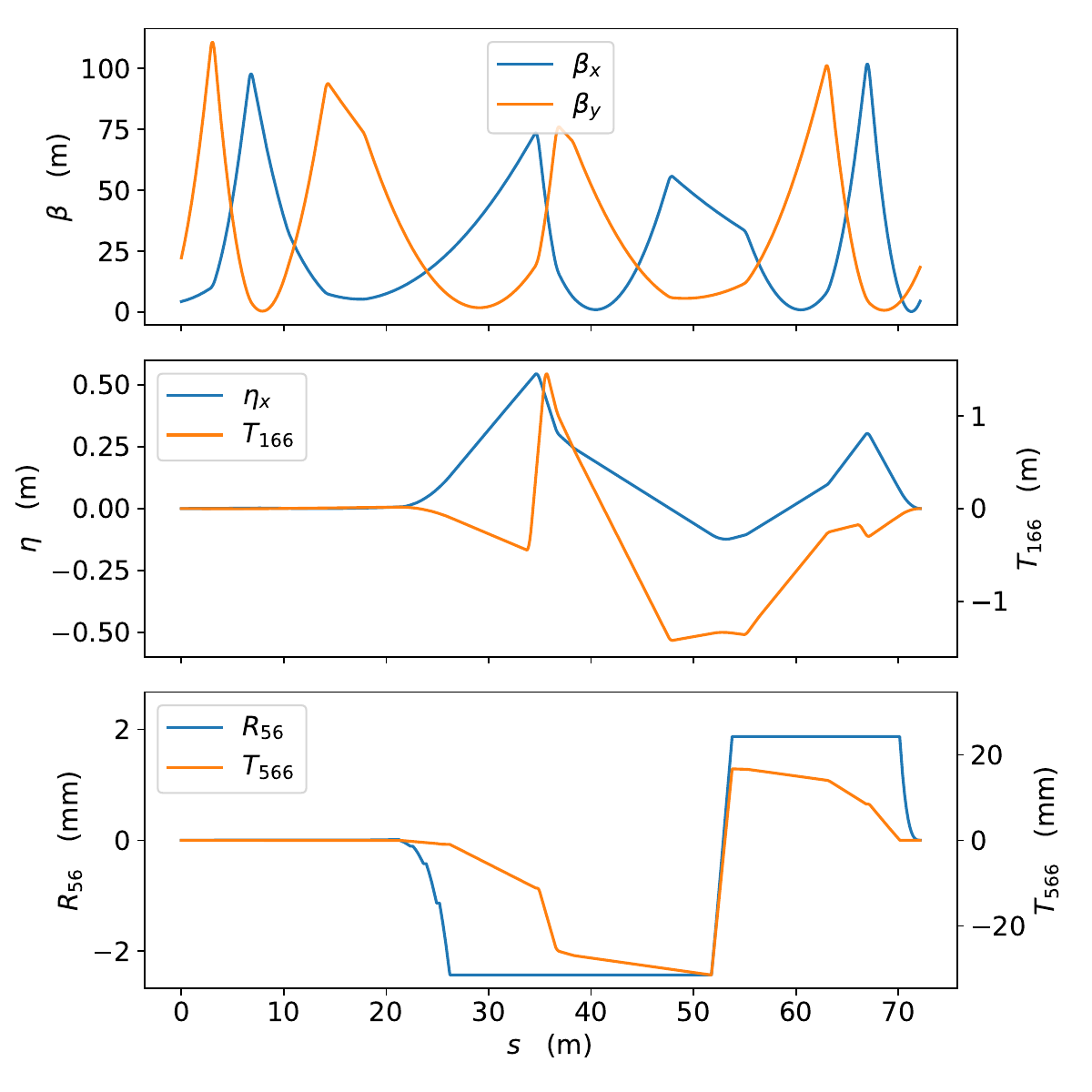}
	\end{center}
		\caption{Lattice functions in KSAL section.  Plots show (top to bottom) beta functions, linear and nonlinear horizontal dispersion, and linear and nonlinear longitudinal dispersion. \label{latticefunctionsksal}}
\end{figure}

Optimisation of the optics in the KSAR/KSAL sections was performed using a combination of Bmad \cite{Sagan:Bmad2006} and custom Python code.  The beta functions are kept (moderately) low, generally below \SI{100}{\metre} throughout, though slightly exceeding this limit in one or two locations.  At the end of the arc, the transverse and longitudinal dispersion ($R_{16}$, $R_{26}$ and $R_{56}$) are zero.  Within the arc itself, quadrupoles are tuned to keep the dispersion within reasonable limits: very high dispersion can lead to emittance dilution and aperture limitations, while dispersion that is too low can make it difficult to correct chromaticity and higher-order dynamics effects with sextupoles.  The horizontal phase advance between the dipoles in the arc is critical for mitigating CSR effects: the procedure used to optimise the phase advance to counter CSR is discussed in section \ref{sec:csrmodel}.  The linear optics functions in the KSAL section are shown in Fig.~\ref{latticefunctionsksal}.


Following optimisation of the linear optics, four sextupoles located at high-dispersion points are used to tune the second-order dispersion ($T_{166}$, $T_{266}$ and $T_{566}$) to zero.  In principle, further optimisation of the nonlinear dynamics could be achieved using octupoles; this has not been done so far. Nonlinear optics functions in the KSAL section are shown in Fig.~\ref{latticefunctionsksal}.  Results from tracking studies to assess the impact of CSR effects in the KSAR/KSAL sections are presented in section \ref{sec:trackingstudies}.

\paragraph{Kicker--septum--straight (KSS)}
Bunches not deflected in the KSAR/KSAL sections follow a straight trajectory through the kickers and septa.  The layout of components in the KSS section is the same as in the KSAR/KSAL section, except with zero bending in the kickers and septa, and an adjustment of the septum length (compared to KSAR/KSAL) to take account of the fact that the reference trajectory (defining the coordinated system) is straight in the KSS section and angled and curved in the KSAR/KSAL sections.  The KSS finishes with a long straight that allows sufficient transverse separation of the trajectories of deflected and undeflected bunches before the next components.


\paragraph{Matching sections (KSA2KS, KSA2F, KSS2KS)}
The KSA2KS (kicker--septum--arc to kicker--septum), KSS2KS (kicker--septum--straight to kicker--septum) and KSA2F (kicker--septum--arc to FODO) sections match between KSAR/KSAL, KSS and FODO sections. Each matching section consists of a number of quadrupoles.  In the case of the KSA2KS and KSS2KS sections, the horizontal phase advance is tuned so that the total phase advance from the first arc section following the linac to the next arc section reached by a bunch (heading to any of the FEL lines) is an integer multiple of $2\pi$: although each arc is designed to minimise bunch distortion from CSR, a phase advance of an integer multiple of $2\pi$ between arcs bending in opposite directions helps to cancel residual CSR kicks between the two arc sections.

In the case of the KSS2KS section, the drift lengths are optimised so that the transverse distance between adjacent FEL lines is \SI{8}{\metre}.




\paragraph{Beamlines 2 and 2S (CSD, CSS, CSS2F)}
FEL-2 and FEL-2S have a transverse separation of \SI{3}{\metre} to allow combining pulses from each line onto a single target.  The geometry and timing constraints lead to a need for specialised sections in the beam transport for these FEL lines. Bunches will be deflected out of the main branch serving FEL lines 2-6 by the usual arrangement of kickers and septa (KSAR), and will initially follow a single beamline heading towards FEL-2 and FEL-2S.  Bunches for FEL-2S will be kicked (through an angle \SI{1.25}{\milli\radian}) by a transverse deflecting cavity (TDC), while bunches for FEL-2 will pass through the TDC at the zero-crossing of the deflecting field and so will travel straight on towards FEL-2.

Following the TDC, bunches for FEL-2S enter the CSD (cavity--septum--dogleg) section.  Taking into account the additional deflection from passing off-centre through three subsequent quadrupoles, bunches deflected by the TDC have a transverse offset of nearly \SI{15}{\milli\metre} at the entrance to the first septum following the TDC.  The arrangement of the septa is the same as in the KSAR/KSAL sections.  The rest of the lattice forms a four-dipole dogleg (with the four septum magnets acting as the first dipole).  Drift lengths are optimised to provide the required \SI{3}{\metre} transverse distance between FEL-2 and FEL-2S.

Bunches heading towards FEL-2 pass through the TDC on the zero-crossing of the RF field, so do not receive a net deflection.  There will be some head-tail tilt resulting from the change in direction of the deflecting field as the bunch passes through the TDC: this can be corrected by a second TDC placed downstream, operating with an appropriate amplitude and phase.  First, however, a long straight is needed after the septum magnets to allow sufficient transverse separation of the FEL-2 and FEL-2S beamlines to avoid physical overlap of components in the two beamlines.  Quadrupole magnets following the long drift are used to adjust the horizontal phase advance between the two TDC's to a half-integer multiple of $2\pi$, and to match the same values of the Twiss $\alpha_x$ and $\beta_x$ functions.

The CSS2F (cavity--septum--straight to FODO) section consists of a number of quadrupoles to match the optics from the straight-ahead (undeflected) TDC section to a FODO section in the beamline heading to FEL-2.




\paragraph{Chicane and chicane matching modules (CSA2CHC, CHC, CHC2F)}
Control over the time delay between X-ray pulses from FEL-2 and FEL-2S is achieved using a variable chicane in the beamline delivering bunches to FEL-2S.  The chicane itself (CHC) is a standard four-dipole design with additional quadrupoles throughout the chicane to maintain isochronous beam transport and to cancel CSR kicks for the full range of chicane path lengths.  A four-quadrupole matching section joins the upstream cavity--septum--dogleg (CSD) section to the chicane; the chicane is matched to the downstream FODO section using another four-quadrupole matching section (CHC2F).




\begin{table}
\begin{center}
\caption{Sequences of sections in the current UK XFEL beam spreader design leading to different FEL lines.}
\begin{tabular}{cccccc}
\hline
FEL-2 & FEL-2S & FEL-3 & FEL-4 & FEL-5 & FEL-6 \\
\hline
KSAR   & KSAR    & KSAR   & KSAR   & KSAR   & KSAR   \\
KSA2KS & KSA2KS  & KSA2KS & KSA2KS & KSA2KS & KSA2KS \\
KSA2CS & KSA2CS  & KSS    & KSS    & KSS    & KSS    \\
CSS    & CSA     & KSS2KS & KSS2KS & KSS2KS & KSS2KS \\
CSS2F  & CSA2CHC & KSAL   & KSS    & KSS    & KSS    \\
FODO   & CHC     & KSA2F  & KSS2KS & KSS2KS & KSS2KS \\
       & CHC2F   & FODO   & KSAL   & KSS    & KSS    \\
       & FODO    &        & KSA2F  & KSS2KS & KSS2KS \\
       &         &        & FODO   & KSAL   & KSS    \\
       &         &        &        & KSA2F  & KSS2KS \\
       &         &        &        & FODO   & KSAL   \\
       &         &        &        &        & KSA2F  \\
       &         &        &        &        & FODO   \\
\hline
\end{tabular}
\end{center}
\end{table}

\subsection{Design optimisation process}

\begin{figure}[t]
	\begin{center}
		\includegraphics[width=\columnwidth,trim={120pt, 190pt, 30pt, 100pt}, clip]{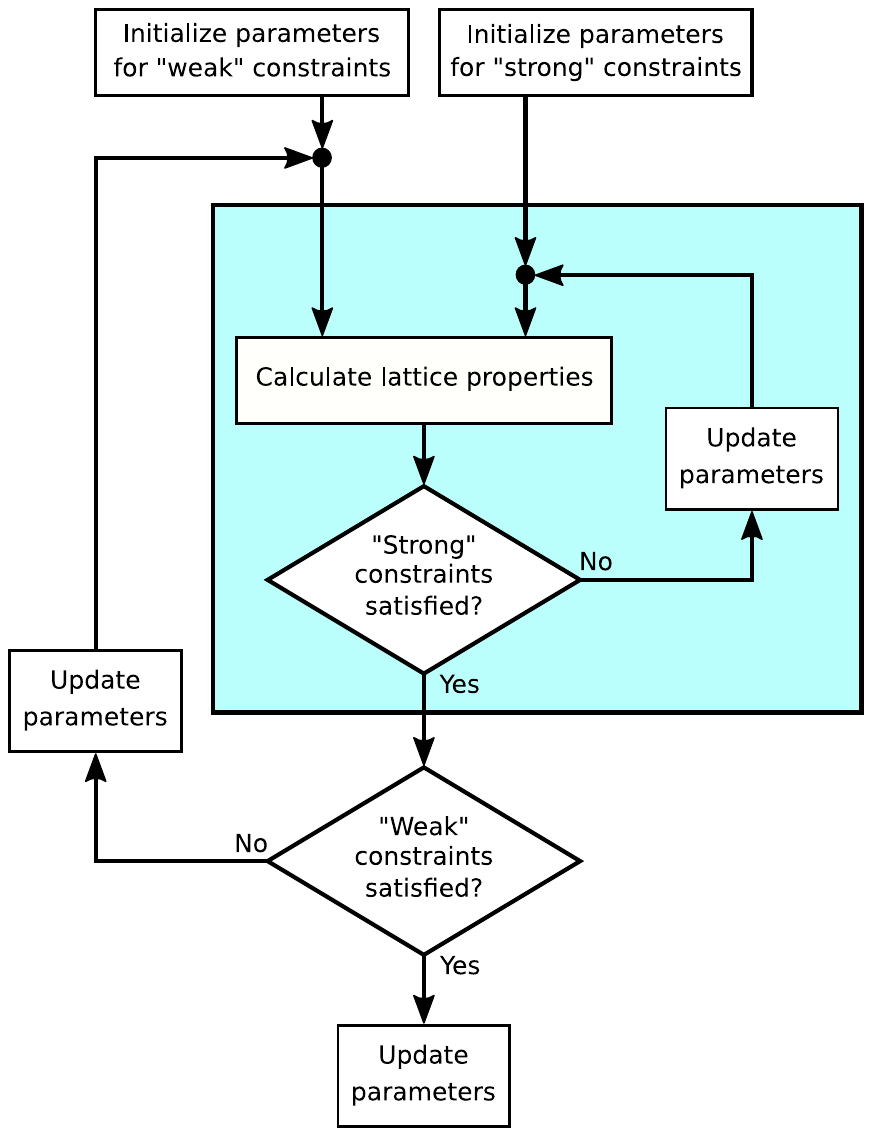}
		\caption{Flowchart of the process for optimizing the optics in each section of the lattice. `Strong' constraints must be satisfied exactly; `weak' constraints do not need to be strictly enforced. Different sets of parameters (quadrupole strengths, drift lengths, etc.) can be used for each set of constraints.} \label{chap4:fig:flowchart}
	\end{center}
\end{figure}

Since the spreader is constructed from a set of standard lattice modules, each module must independently satisfy a range of beam dynamics requirements. The optimisation is complicated by the fact that the requirements are interconnected, e.g.~lattice functions affect the phase advances that impact cancellation of CSR kicks in the arcs. In addition, in the optimisation of each lattice module some constraints (such as the values of the optical functions at the start and end of the module) are `strong' constraints that must be matched exactly, while other constraints (such as the magnet strengths and overall length of the module) are `weak' in the sense that a range of values may be acceptable, but some values are more desirable than others. Standard accelerator codes include optimisation routines, but to address the specific features and complexity of the optimisation of each individual lattice module together with the overall design, a custom optimisation process was developed: this is shown schematically in Fig.~\ref{chap4:fig:flowchart}.

Typically, optimising the design of an accelerator beamline involves
specifying a set of variables (component parameters such as quadrupole
strengths and drift lengths), a set of constraints (such as the values of
optical functions at chosen locations along the beamline), and a set of
weights to indicate the importance (strength) of each constraint.  Optimisation
then involves minimising a penalty function $f$:
\begin{equation}
f(p_1, p_2, \ldots, p_M) = \sum_n w_n \big(y_n(p_1, p_2, \ldots p_M) - \hat{y}_n\big)^2,
\end{equation}
where $p_1, p_2, \ldots, p_M$ are the variables, $y_n$ are the constraints
with the `target' values $\hat{y}_n$, and $w_n$ are the weights. Some
standard optimisation algorithms allow the specification of additional
constraints that limit the range over which different component parameters
can be varied (for example, to prevent a drift length becoming negative).

In the case of the UK XFEL beam spreader, direct application of a standard
optimisation routine to each module of the lattice generally gives poor
results.  This is because the `strong' constraints, to ensure that they
are matched exactly, need to be assigned large weights, while the `weak'
constraints can be given lower weights.  However, it is then often found that
the constraints with lower weights are poorly achieved; and while increasing
the weights on these constraints can improve the extent to which they are
achieved, this often comes at the cost of reducing the accuracy with which
the more critical (strong) constraints are achieved.  To address this issue,
in optimising the lattice modules for the UK XFEL beam spreader, the strong
and weak constraints were divided into separate sets, each of which could be
optimised separately. The set of strong constraints included the values of
the lattice functions at the start and end of the lattice module, and (in
the case of modules with curved trajectories) the dispersion at the end of
the module and the phase slip ($R_{56}$ element of the transfer matrix). For
optimisation of the strong constraints, a minimal set of component parameters
was chosen that would allow exact matching of the constraints. Although this
step of the process is designed so that the strong constraints can always be
achieved, the solution may still not be ideal in the sense that the values
of some parameters or optical properties may be outside a desirable range.
For example, matching the beta functions at the start and end of a beamline
section may be possible just by varying the strengths of a small set of
quadrupoles; but the beta functions between the start and end may reach
very large values, which can increase the sensitivity of the beamline
to errors in quadrupole strengths.  The strong constraint optimisation was
therefore placed within an `outer loop' involving optimisation of the weak
constraints: the outer loop optimisation aimed to minimise a penalty
function by varying additional variables (for example, drift lengths).
The overall process is illustrated in Fig.~\ref{chap4:fig:flowchart}.
The process was implemented in a custom Python script, which calculated the optics, beamline geometry, and transverse offsets caused by estimated CSR kicks, for a given set of optimisation input parameters. A combination of Nelder-Mead \cite{nelder1965simplex} and Powell \cite{powell1964efficient} methods were used to perform the optimisation of these parameters. 

The advantage of this approach to the optimisation of each section of the
beamline, with an inner loop for strong constraints and an outer loop for
weak constraints, is that it provides much greater control over the design
process. The way in which the spreader is constructed from a set of modules
means that certain properties, such as values of the beta functions and
dispersion at the entrance and exit of each module, must be matched exactly to
specified values: this allows variations in the layout to be readily
achieved by adding, subtracting or changing the order of modules, while
maintaining the overall optical properties of the beamline without needing
to rematch either individual modules or the beamline globally.  The inner
loop of the optimisation process ensures that the optical functions always
have the correct values to provide the necessary flexibility in changing
the layout. Optimisation algorithms also work more effectively when the
numbers of variables and objectives are small, and there is a well-defined
relationship between variables and constraints (so that the system overall
is neither over- nor under-constrained).

The drawback of the approach is that it does not necessarily lead to a
design that is optimal in a global sense.  For example, allowing some
variation in the lattice functions at the boundary between different
modules at different locations in the spreader may lead to a more compact
design, potentially requiring fewer components.  At an early stage of the
design process, however, where different layout options are still being
explored, the benefits of maintaining a modular approach to the lattice
design outweigh the drawbacks.  Once a particular layout has been chosen,
based on beam dynamics properties and engineering and cost considerations, 
then a final stage of optimisation can be performed to produce the final
beamline design.

\begin{figure}[t]
	\begin{center}
		\includegraphics[width=0.98\columnwidth, trim={0pt, 0pt, 0pt, 0pt}, clip]{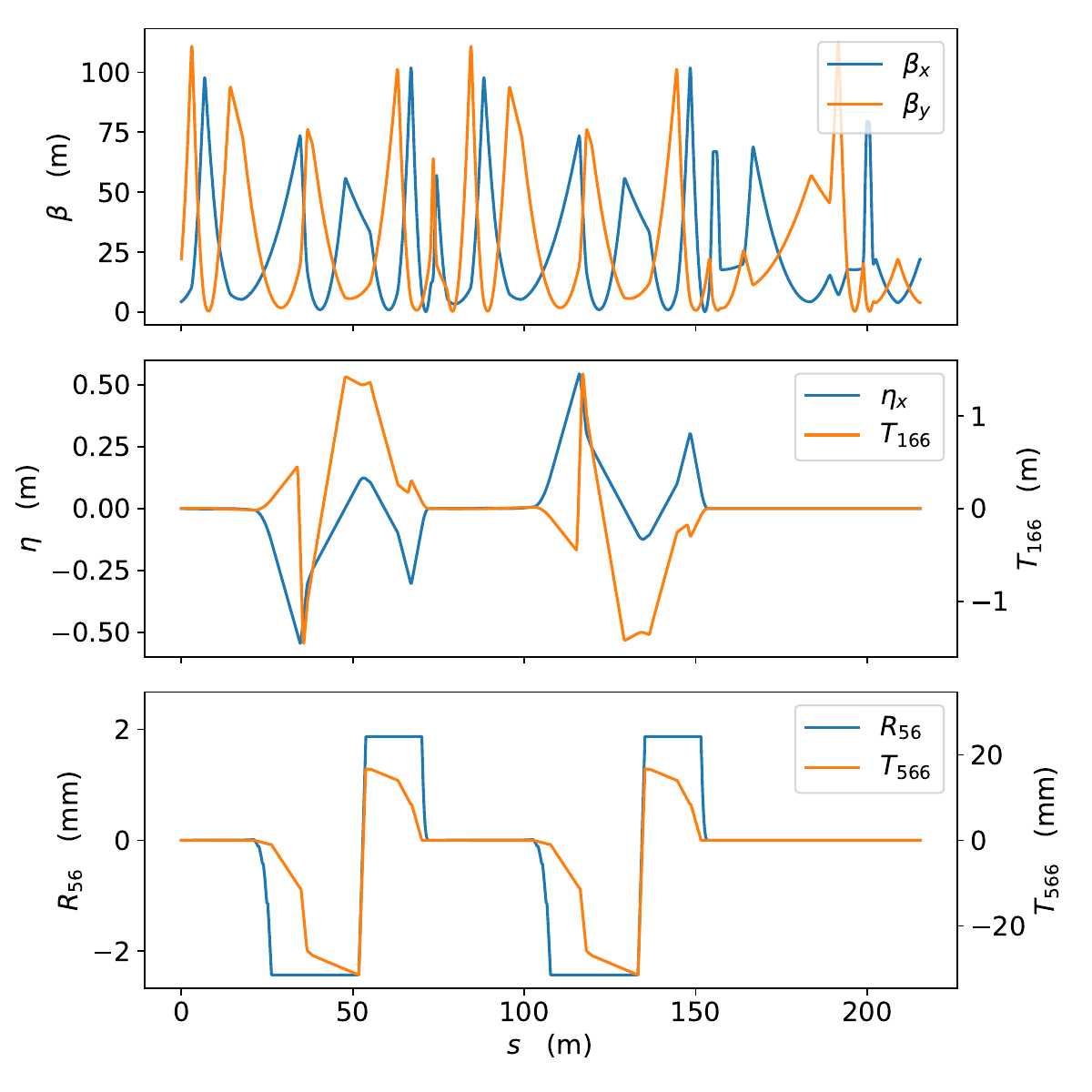}
	\end{center}
		\caption{Lattice functions in FEL-2.  Plots show (top to bottom) beta functions, linear and nonlinear horizontal dispersion, and linear and nonlinear longitudinal dispersion. \label{latticefunctionsfel2}}
\end{figure}

\begin{figure}[t]
	\begin{center}
		\includegraphics[width=0.98\columnwidth, trim={0pt, 0pt, 0pt, 0pt}, clip]{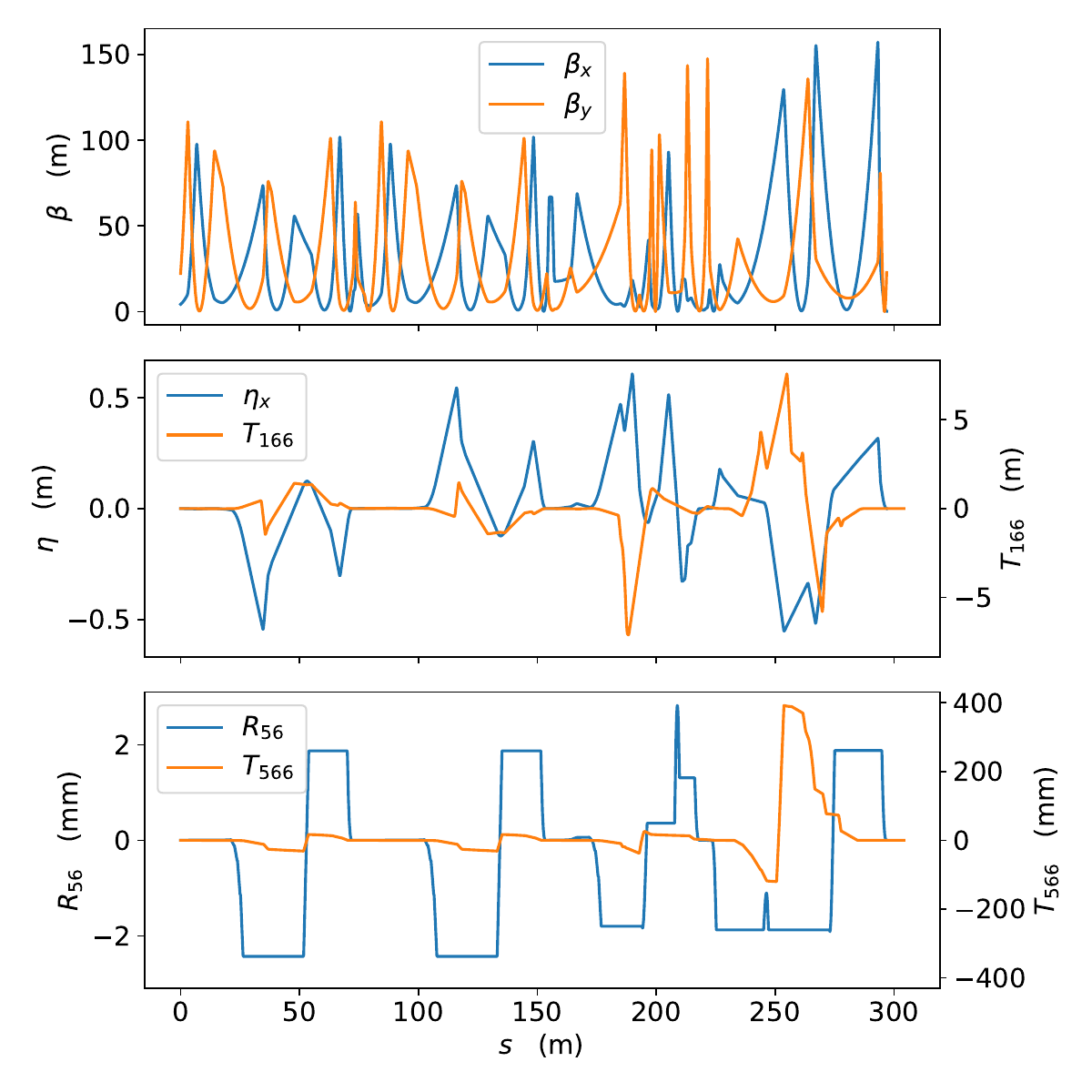}
	\end{center}
		\caption{Lattice functions in FEL-2S.  Plots show (top to bottom) beta functions, linear and nonlinear horizontal dispersion, and linear and nonlinear longitudinal dispersion.\label{latticefunctionsfel2S}}
\end{figure}

\begin{figure}[t]
	\begin{center}
		\includegraphics[width=0.98\columnwidth, trim={0pt, 0pt, 0pt, 0pt}, clip]{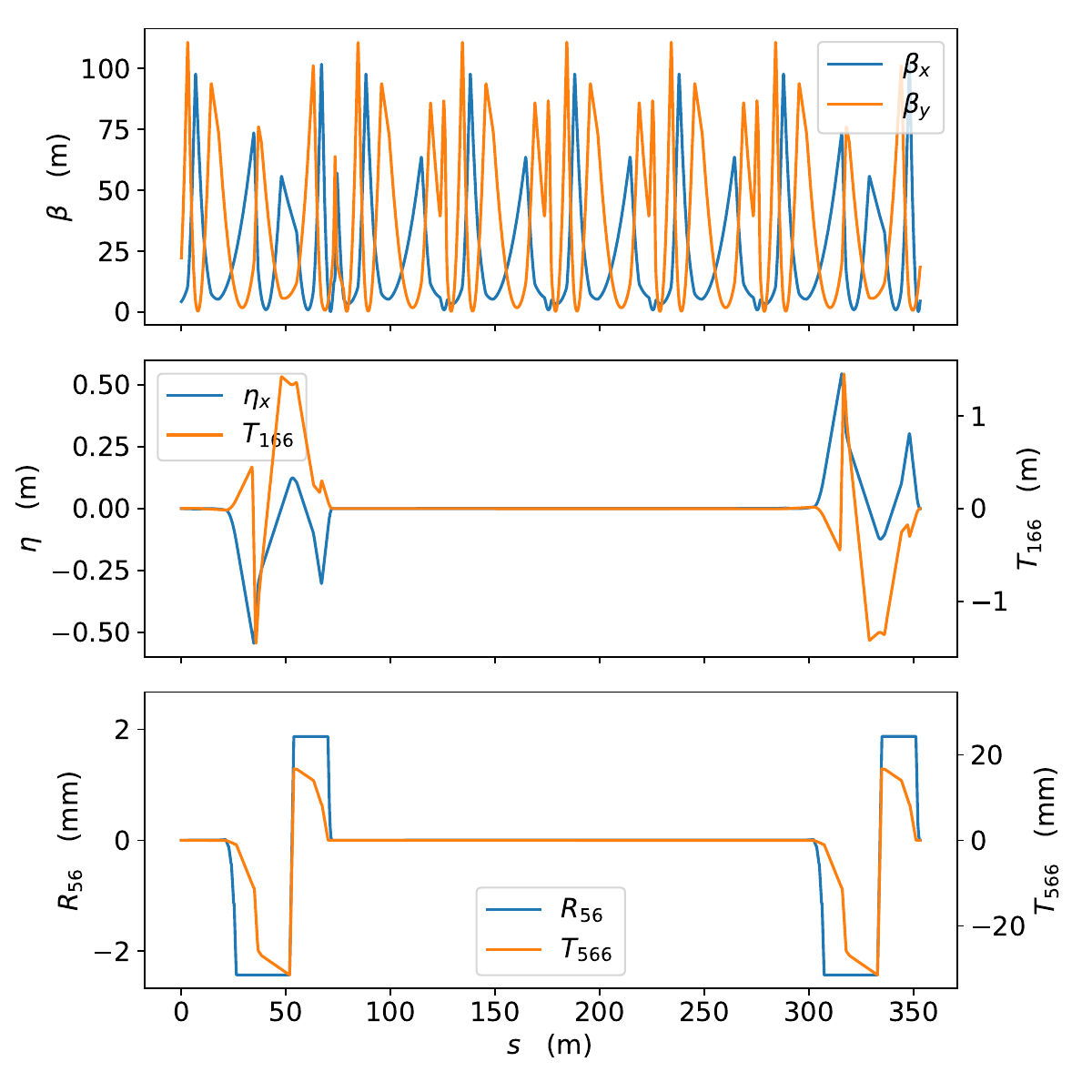}
	\end{center}
		\caption{Lattice functions in FEL-6.  Plots show (top to bottom) beta functions, linear and nonlinear horizontal dispersion, and linear and nonlinear longitudinal dispersion. \label{latticefunctionsfel6}}
\end{figure}

Optics functions in selected beamlines in the current version of the UK XFEL
beam spreader are shown in Figs.~\ref{latticefunctionsfel2} (FEL-2), \ref{latticefunctionsfel2S} (FEL-2S) and \ref{latticefunctionsfel6} (FEL-6).  The plots in each figure show the lattice functions from the exit of the linac to the entrance of the FODO (straight) section leading directly to the respective undulator.
FEL-2 and FEL-2S are the shortest beamlines that include arc sections: these beamlines will provide two-colour and X-ray-pump--X-ray-probe operation (see section~\ref{sec:operationmodes}).  The additional bending in the FEL-2S beamline, associated with the dogleg separating the two beamlines and in the variable path-length adjustment chicane can be seen in the dispersion functions in Fig.~\ref{latticefunctionsfel2S}.  Some differences in the beta functions can also be seen; but the beta functions in sections that share a common design are similar.

FEL-6 (Fig.~\ref{latticefunctionsfel6}) is the longest beamline in the spreader.  There are clear similarities in the beta functions, dispersion and longitudinal dispersion with the corresponding functions in FEL-2 (Fig.~\ref{latticefunctionsfel2}); the significant difference between these two beamlines is the additional length of straight transport section between the first and second arcs in the beamlines.

\subsection{CSR model\label{sec:csrmodel}}

\draftnote{blue}{
\begin{itemize}
\item Discuss the single-kick model used for CSR effects in the optimisation process.
\item Include reference to Chen et al.~\cite{Chen2026}
\end{itemize}
}


When a bunch of electrons passes through a dipole, the energies of the electrons change because of incoherent and coherent synchrotron radiation. CSR in particular can cause large changes in energy when the bunch has high peak current.  Dispersion in the dipole then results in significant changes in the horizontal trajectories of particles.  Over a section of beamline containing many dipoles, CSR effects accumulate, leading to potentially damaging distortion of the distribution of particles in phase space that may be observed (for example) in increases in slice emittance.

In a simple model of CSR, the change in trajectory of a particle resulting from the change in energy in a dipole may be represented as a transverse kick. It can then be possible to tune the optics in a beamline so that over some sequence of dipoles, the CSR kicks cancel (a particular formalisation and application of this method can be seen at, for example  \cite{PhysRevLett.110.014801}).This strategy was applied in bending sections of the UK XFEL beam spreader. The steps in optimising the optics to minimise CSR effects were as follows.
First, the average change in energy deviation $\delta$ of a particle in a dipole was estimated using a `single kick' model \cite{SALDIN1997373,derbenev1995}:
\begin{equation}
\langle \Delta \delta \rangle \approx -0.2459 \frac{N_e r_0}{\gamma \sigma_z^{4/3}} \rho^{1/3} \theta,
\label{csrenergykickestimate}
\end{equation}
where $N_e$ is the number of particles in a bunch, $r_0$ is the classical radius of the electron, $\sigma_z$ is the rms bunch length, $\rho$ is the bending radius of the dipole, and $\theta$ is the bending angle of the dipole.
This simple model allows an initial tuning of the optics using (matrix-based) optics calculations, without the need for particle tracking: the energy change (\ref{csrenergykickestimate}) is applied at the centre of each dipole, and an optics code is used to tune the quadrupoles to minimise the change in trajectory after the final dipole in an arc section.

Although this first step provides a simple and convenient way for an initial tuning of the optics, there can still be significant phase space distortion when a bunch of particles is tracked (with CSR effects included) through the beamline: this is because the energy loss of individual particles can be significantly different from the estimate obtained from (\ref{csrenergykickestimate}) and will vary depending on the position of the particle in the bunch.  Also, energy changes can take place along the entire length of a dipole rather than at just a single point.  A second optimisation step was therefore performed, in which a bunch was tracked through the beamline with the quadrupole strengths found from the first step, and the mean change in energy deviation from CSR and space-charge in each dipole was found from the tracking code.  The mean energy change from the tracking code was then used instead of the analytical estimate (\ref{csrenergykickestimate}) to re-optimise the quadrupole strengths.

Particle tracking in the optimisation process was carried out using Bmad \cite{Sagan:Bmad2006}.  Although a 1D CSR model was used, tracking also included space-charge effects, which can contribute to changes in energy deviation of the particles.  The longitudinal space-charge kick depends on the transverse beam sizes (as well as on the particle positions): changing the optics in the beamline therefore affects the energy loss in the dipoles.  To account for this, the second optimisation step (described above) was iterated, with the mean energy loss in a bunch recalculated from particle tracking after each re-optimisation of the quadrupole strengths.  Iteration continued until there was no significant further change in the phase space distribution of particles in a bunch after the final dipole.  Although this process still involves a number of approximations, it was found to be effective in minimising the phase space distortion from CSR in individual arc sections.

In the current design for the UK XFEL beam spreader, each beamline (from the exit of the linac to a selected undulator line) includes two arc sections. The optics can then be further optimised to cancel residual phase space distortion from each arc: this is achieved by tuning the phase advance between arc sections so that the residual distortion from CSR in the first arc (modelled as a transverse kick) is cancelled by the CSR in the second arc.  Since the arcs in the transport to each undulator are essentially the same, with just the direction of the bending reversed, cancellation of the residual CSR effects can be achieved by tuning the (horizontal) phase advance between the arc sections to an integer multiple of 2$\pi$.


It should be noted that the optimisation process described here only addresses phase space distortion from CSR on the scale of the bunch length.  There are other effects of CSR (including, for example, microbunching) that are not mitigated using this method.  Further work is needed to understand more fully the potential impact of microbunching in the UK XFEL beam spreader, and to determine (if necessary) appropriate mitigation techniques.

\section{Operation modes\label{sec:operationmodes}}

\subsection{Two-colour mode\label{twocolourmode}}
The UK XFEL science case identified a need to provide XFEL pulses with two distinct peaks in the photon energy spectrum. There are various
ways in which this could be achieved (see, for example, \cite{CHIADRONI201427,PhysRevAccelBeams_22_030702,PhysRevAccelBeams_24_082801,PhysRevResearch_4_L022025,Li_18,app13010067,Cho2023-ki,10_1117_12_2665579}); but one option that
would provide significant flexibility would be to place two separate
FEL undulators, tuned to radiate at different wavelengths, in
the same tunnel with a small transverse separation (of order a few metres).
In this scheme, the photon pulses from separate bunches travelling
simultaneously down the two undulators can be directed to the same user
station by the photon transport following each undulator. 

\begin{figure*}[t]
	\begin{center}
		\includegraphics[width=12cm]{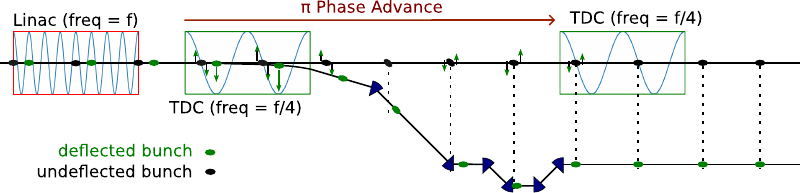}
		\caption{Bunches for two-colour and X-ray-pump--X-ray-probe operation at various points during their passage through the spreader to FEL-2 and FEL-2S.  An undeflected bunch (black) enters the first TDC on the zero-crossing of the field, so the bunch overall receives no deflection, but the head and the tail are kicked in opposite directions (black arrows show the transverse momentum). This bunch goes through a phase advance of $\pi$ to the second TDC, which it again enters on the zero-crossing.  Because the direction of motion has reversed (due to the phase advance) the head and tail now receive kicks that cancel their transverse momentum.  A deflected bunch (green) enters the first TDC at the peak of the deflecting field, so receives a net deflection towards the beamline heading to FEL-2S.  The path length for the deflected bunch is longer than the path length for the undeflected bunch; the VPLA chicane allows for changing the relative timing between the bunches.} \label{chap4:fig:spreadertiming}
	\end{center}
\end{figure*}

Implementation of a `two-colour mode' in this way places some demands
and constraints on upstream systems.  In particular, the two bunches to be
delivered to the separate undulators must have some separation (in time) at
the entrance to the beam spreader, so that they can be directed to different
beamlines.  A large time separation would make it easier to select the path
for each bunch, since this would reduce the speed at which a deflection
component (such as a magnetic kicker) would need to operate.
However, the time separation needs to be compensated by differences in path
length between the separation point and the entrance to each undulator, and
a large path length difference would require significant bending in one of
the beamlines, which could adversely impact beam quality.  To reduce the
necessary difference in path length between the beamlines,
the time separation between the bunches needs to be as small as possible:
this in turn places demands on the injection system and on the bunch
separation components in the beam spreader.  In the UK XFEL, it is proposed
to use two separate injectors that can be run simultaneously to
deliver bunches to the main linac separated by a small number of RF buckets.
On exiting the linac, a transverse deflecting cavity (TDC) will be used for
directing the bunches to different beamlines, rather than magnetic kickers.

The use of a TDC for deflecting closely-spaced bunches to different beamlines
implies that the bunch time separation $\Delta t$ in the TDC must be either
$\Delta t = (2n+1)/2f_\mathrm{TDC}$ or $\Delta t = (2n+1)/4f_\mathrm{TDC}$, 
where $f_\mathrm{TDC}$ is the TDC RF frequency, and $n$ is an integer.  In
the former case, with the cavity phase set so that the first bunch receives
maximum transverse deflection in one direction, the second bunch will
receive maximum deflection in the opposite direction. In the latter case,
if the first bunch receives maximum transverse deflection, the second
bunch will arrive at the zero-crossing of the TDC RF field, and will
continue along a straight trajectory.

The constraints on the bunch separation in the TDC in turn imply some
constraints on the bunch separation in the main linac, and on the
relationship between the RF frequencies of the TDC and the main linac.  In
general, we can write the bunch separation in the linac
as $(2n+1)/f_\textrm{ML} = (2n+1)/hf_\textrm{TDC}$ for some value $n$
(where $f_\textrm{ML}$ is the RF frequency in the main linac).
Then, if $h = 4$ (so that the TDC is operating at the fourth subharmonic
of the main linac frequency), the bunches will be separated by a multiple
$(2n+1)/4$ of the TDC period: if $n$ is an integer, the separation will be an
odd multiple of a quarter of the TDC RF period.  In that case,
if the first bunch is timed to arrive at a maximum of the deflecting 
field in the TDC, the second bunch will arrive at a zero-crossing.  This
scheme, illustrated schematically in 
Fig.~\ref{chap4:fig:spreadertiming}, is the one currently proposed for the
UK XFEL for two-colour operation.

The first (deflected) bunch will be further deflected by passing through a
sequence of septum magnets; the trailing bunch (that is not deflected by the TDC)
will pass through the field-free regions of the septa. The first bunch will
travel along a beamline with a longer path length such that the two bunches
arrive simultaneously at their respective undulators. For an
ultra-relativistic beam, the \SI{0.769}{\nano\s} separation between two
bunches in consecutive buckets in the main linac corresponds to a distance
of \SI{23.1}{\centi\m}; therefore, the path to one of the undulators has to
be \SI{23.1}{\centi\m} longer than the path to the other for the pulses to
arrive at each simultaneously. In the current lattice design, the dogleg
section of the beamline to first undulator provides \SI{12.1}{\centi\m} of the
additional required path length. A variable path length adjustment chicane
(CHC) will provide up to \SI{12}{\centi\m} of further delay, therefore the chicane can be tuned such that the total delay from both the dogleg and the chicane is \SI{23.1}{\centi\m}.

\subsection{X-ray-pump--X-ray-probe
\label{xraypumpxrayprobe}}

The method of delivering two-colour pulses described in section
\ref{twocolourmode} can be extended to allow variable time separation
between the pulses: this provides the ability to operate the XFEL for
pump--probe experiments requiring X-ray photons (at separate energies)
for both pump and probe pulses.  Ideally, the time delay between the
pulses should be continuously variable over a wide range.  Some variation
in time separation can be achieved simply by increasing the number of
buckets between electron bunches in the linac; however, the requirement
that the bunch separation in the linac be an odd number of RF wavelengths
means that this technique can only change the time delay between pump and
probe pulses in steps of twice the RF period (steps of \SI{1.52}{\nano\s}
in the case of UK XFEL).

\begin{figure*}[t]
	\begin{center}
		\includegraphics[width=11cm]{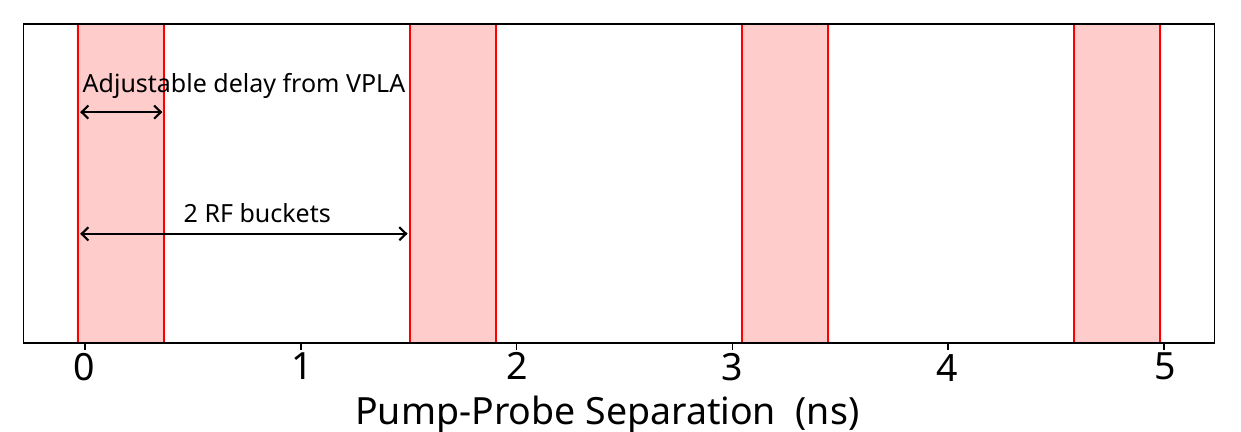}
		\caption{Time separation between pulses in X-ray-pump--X-ray-probe operation mode, using a combination of changes of electron bunch  separation in the linac (providing changes in steps of \SI{1.52}{\nano\s}) and path length changes using a variable path length adjustment chicane (VPLA, providing continuous variation over a limited range). The red regions show the range of possible pump--probe separations that can be provided by this combination, in the case of the pump and pulse probes being provided by separate, closely-spaced undulators.} 
        \label{chap4:fig:PPseprange}
	\end{center}
\end{figure*}

Introducing a variable chicane into one of the electron beam transport
lines in the beam spreader potentially allows for continuous variation of
the pump--probe time separation.  With a chicane (or set of chicanes)
providing a sufficiently large range in the change in path length, the
combination of changing the bunch separation in the linac and adjusting the
path length in the chicane can, in principle, provide continuous pump--probe
time separation over an unlimited range.  However, to achieve this, a
chicane would need to provide a change in path length between zero and
\SI{0.456}{\m}: this is a considerable change for a magnetic chicane in a
high-energy electron beamline.  Practical considerations as well as beam
dynamics issues (including, for example, effects of CSR in the chicane
dipoles) mean that with realistic constraints a more achievable operation
scenario would be for the pump--probe time separation to be continuously
variable only within `bands' separated by twice the RF period: this is
illustrated in Fig.~\ref{chap4:fig:PPseprange}.


X-ray-pump--X-ray-probe capability is included in the current UK XFEL beam spreader design in beamlines FEL-2S (X-ray-pump) and FEL-2 (X-ray-probe). The VPLA chicane in the FEL-2S beam line is designed so that at maximum delay, electron bunches in successive linac buckets arrive at the FEL-2 and FEL-2S undulators at the same time (two-colour operation).  Reducing the delay in the VPLA will mean that bunches arrive at the FEL-2S undulator (X-ray pump pulse) ahead of bunches arriving at the FEL-2 undulator (X-ray probe). 

\section{Electron beam separation technologies\label{sec:separationtechnologies}}
To direct electron bunches to different beamlines in the beam spreader, 
a combination of fast kickers and DC septa magnets will be used.  The
current design assumes a required transverse separation of
$\approx$\SI{15}{\mm} between bunch trajectories entering either side of
the blade in the first septum magnet.  The required kick can be provided
either by a series of 12 fast kickers, or a single transverse deflecting
cavity (TDC).

While a TDC can provide a larger kick than a single magnetic (stripline)
kicker, allowing some reduction in overall beamline length, the drawback
is that non-deflected bunches (crossing the TDC on the zero-crossing of
the RF field) are given some head-tail transverse tilt by the deflecting
field.  Although the tilt will be small (depending on the bunch length and
TDC frequency) it will need to be corrected using a second TDC installed
for this specific purpose in the undeflected bunch beamline.  Phase jitter
can lead to both trajectory jitter and some residual head-tail transverse
tilt.  The effects can build up for bunches that pass through multiple
separation points between the linac exit and an XFEL undulator.  Further
studies are needed to assess the size of the possible effects, and to 
determine the necessary tolerances on TDC RF phase (and amplitude)
stability.

A further complication arises from the need to vary the phase at which
successive bunches arrive at different TDCs.  Consider, for example, two
bunches that pass undeflected through one TDC, but must be directed down
different beamlines (to different XFEL beamlines) by a second TDC.  The
fact that the bunches must pass through the first TDC at the same phase, but
then pass through the second TDC at different phases implies that the two
TDCs must operate at different frequencies.  Since there must be a simple
harmonic relationship between the main linac RF frequency and the RF
frequency of each TDC, a consequence of needing TDCs to operate at different
frequencies is that there are additional constraints on the bunch separations
in the linac.  For X-ray-pump--X-ray-probe operation, this increases the
step size between different bands of achievable time separation shown in 
Fig.~\ref{chap4:fig:PPseprange}.  For each separation point through which
the pump and probe bunches pass, the step size will be increased by a factor
of two.  For this reason, it is preferable to use magnetic kickers up to
the point where the bunches for pump--probe pulses are directed to a
beamline that is then split for the pump and probe pulses, and to use TDCs
only where it is necessary to separate closely-spaced bunches (i.e.~bunches
spaced by a small number of RF wavelengths in the main linac).


A final point to consider is the impact that the failure of an individual component would have on operation. If a single magnetic kicker was to fail, this could be compensated by increasing the strength of the other eleven kickers in the sequence; although not ideal, this would allow continued operation until a repair could be carried out. However, if a TDC was to fail, this would interrupt operation for the beamline relying on the TDC for delivery of bunches (although operation of the `straight-ahead' beamline could continue).

Taking all the above issues into account, the current configuration for the UK XFEL uses magnetic kickers for the first and second separation points in the beam spreader. The separation for the two-colour/pump--probe beamline must use a TDC because of the need to separate bunches with time delays as short as \SI{1.52}{\nano\s}. For the remaining separation points, either magnetic or TDC kickers could be used.

\section{Tracking studies\label{sec:trackingstudies}}

To assess the impact of transport through the spreader on bunch properties
at the undulators, tracking studies were performed using Bmad \cite{Sagan:Bmad2006}. Two initial particle distributions were used: a simple Gaussian distribution with nominal beam size, bunch length and energy spread, and a `modelled' distribution obtained from tracking simulations of upstream sections, including the main linac bunch compressor \cite{Davut:UKXFEL2025,Dixon:UKXFEL2026}.
Because there is no design at present for a matching section from the main linac to the beam spreader, an initial transformation was applied to the modelled bunch from the linac so that the phase space distribution matched the optical functions at the entrance to the beam spreader. The Bmad tracking simulations were carried out with effects of incoherent and coherent synchrotron radiation in the dipole magnets included. Transfer maps for individual elements included terms up to sixth order.

\begin{figure*}[t]
	\begin{center}
		\subfigure[Gaussian bunch]{\includegraphics[width=0.9\columnwidth, trim={0pt, 0pt, 0pt, 0pt}, clip]{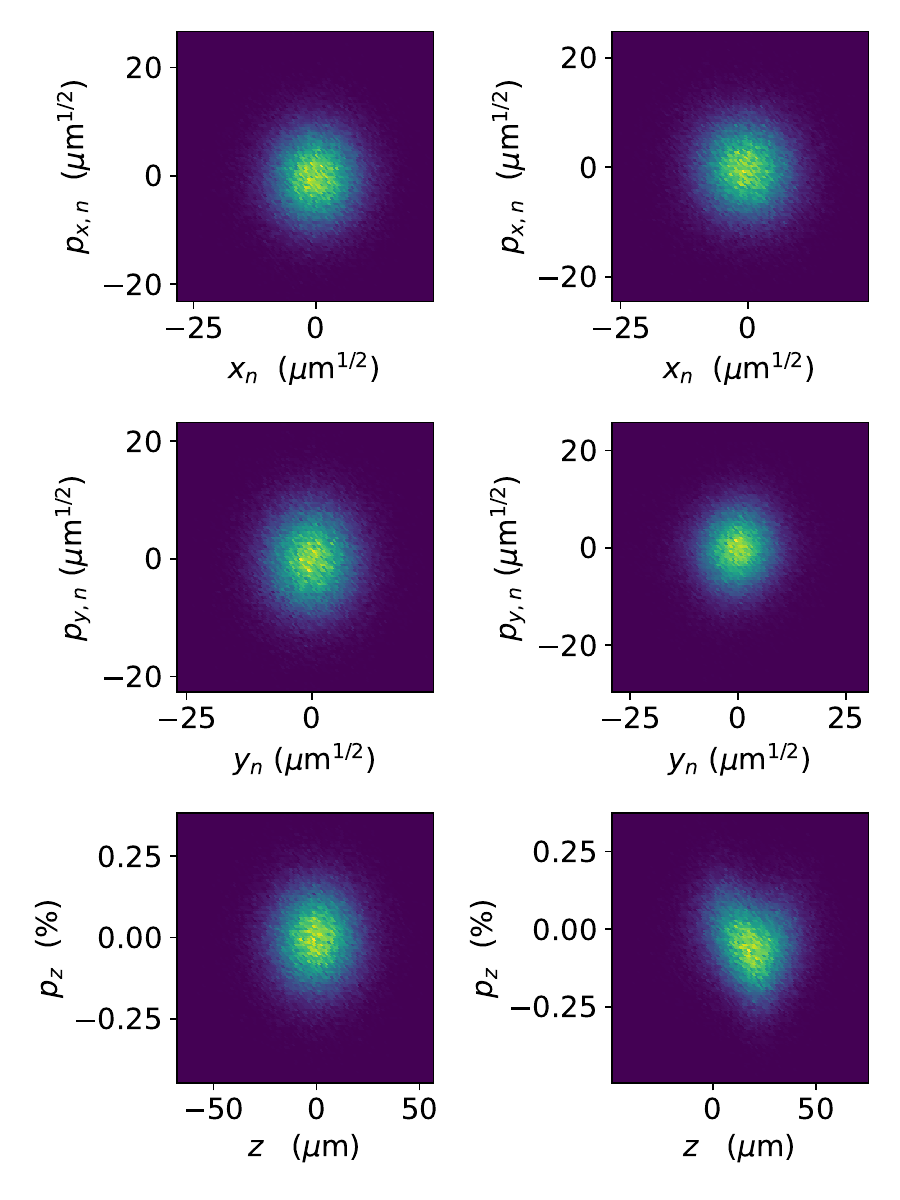}}
        \hspace{0.5cm}
		\subfigure[Modelled bunch]{\includegraphics[width=0.9\columnwidth, trim={0pt, 0pt, 0pt, 0pt}, clip]{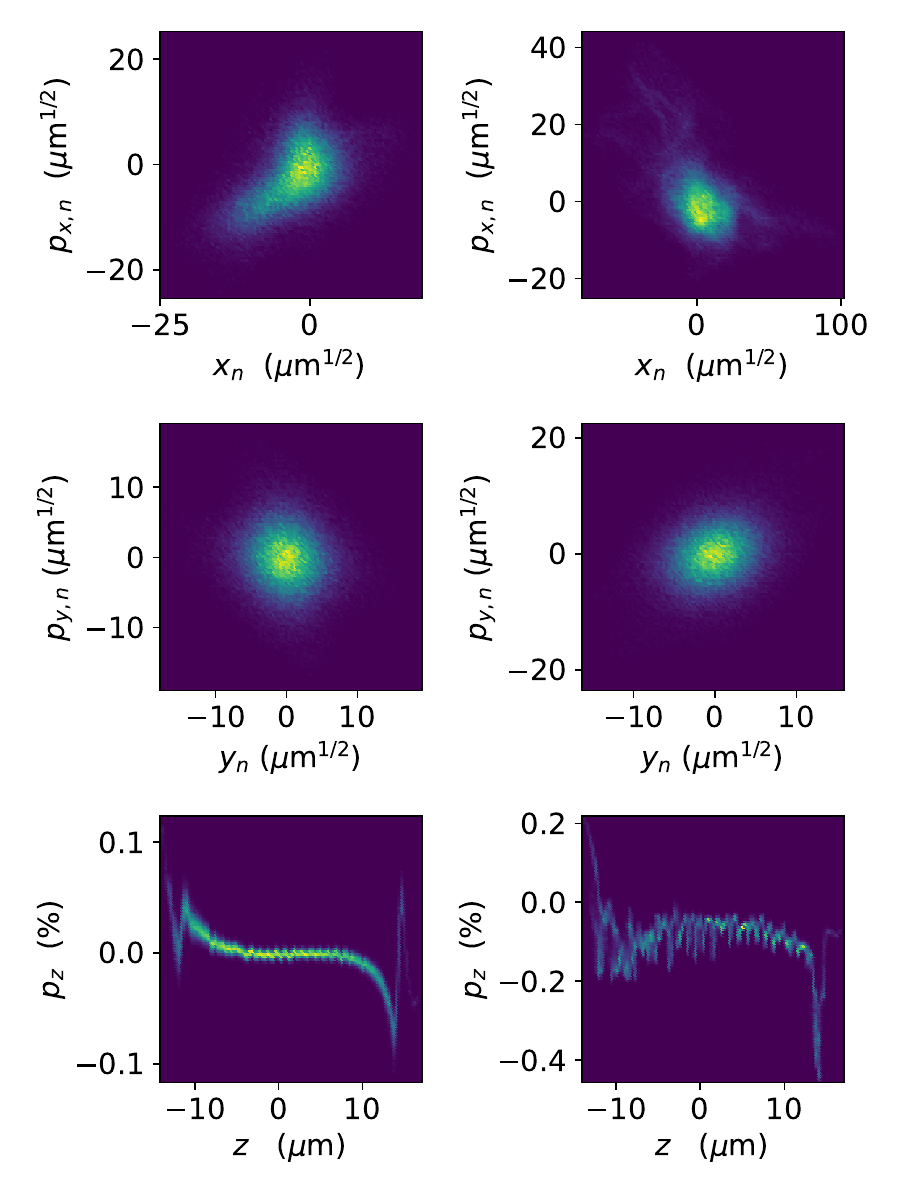}}
		\caption{Phase space for (a) a Gaussian bunch and (b) a modelled bunch in the beamline for FEL-2.  The plots in the left-hand column in each case shows the phase space at the start of the beamline; the plots in the right-hand column show the phase space at the end of the beamline.  Within each column, plots show (from top to bottom) the horizontal, vertical and longitudinal phase space distributions.  Note that normalised variables are used for the transverse dimensions, so that a bunch correctly matched to the optics would have a circular profile in the plot.} \label{phasespacefel2}
	\end{center}
\end{figure*}

Figure \ref{phasespacefel2} shows a comparison between initial and final phase space distributions in FEL-2.  In the case of the Gaussian bunch, although some distortion is visible (in particular, in the longitudinal phase space) the overall size and shape of the bunch are well preserved.  Stronger effects are visible in the case of the modelled bunch, though the transverse phase space distributions appear to be not too severely affected.  Some increase in the energy spread is visible, with some indications of microbunching.

\begin{figure*}[t]
	\begin{center}
		\subfigure[Gaussian bunch]{\includegraphics[width=0.9\columnwidth, trim={0pt, 0pt, 0pt, 0pt}, clip]{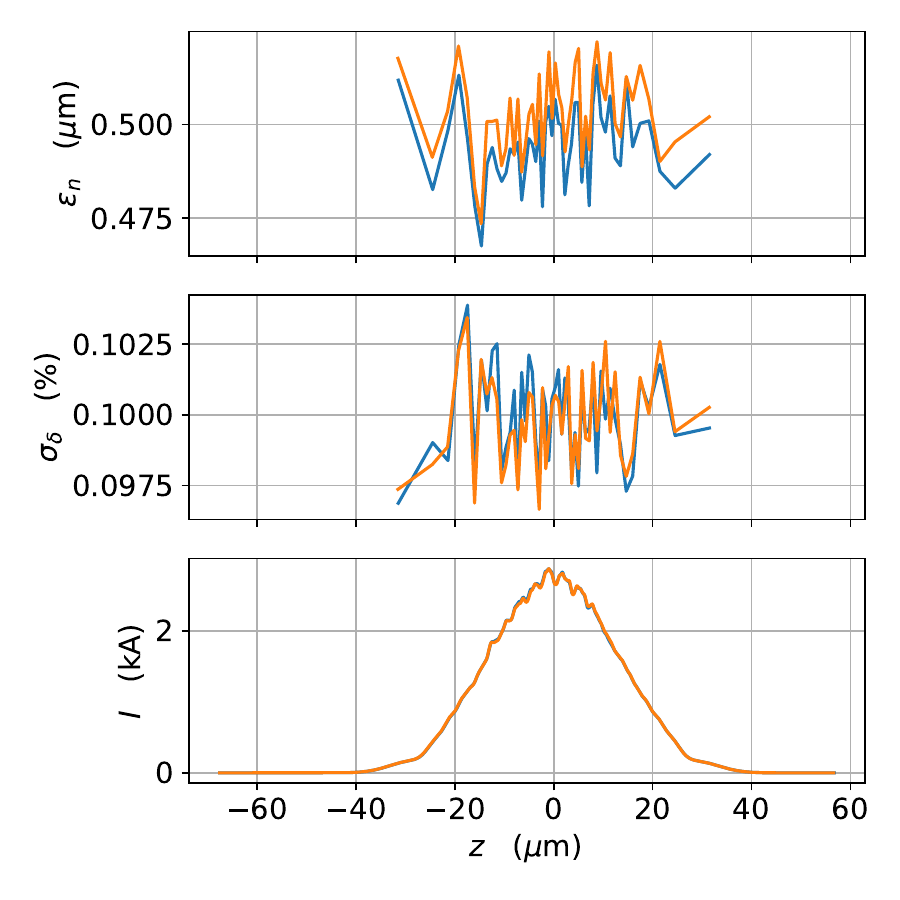}}
        \hspace{0.5cm}
		\subfigure[Modelled bunch]{\includegraphics[width=0.9\columnwidth, trim={0pt, 0pt, 0pt, 0pt}, clip]{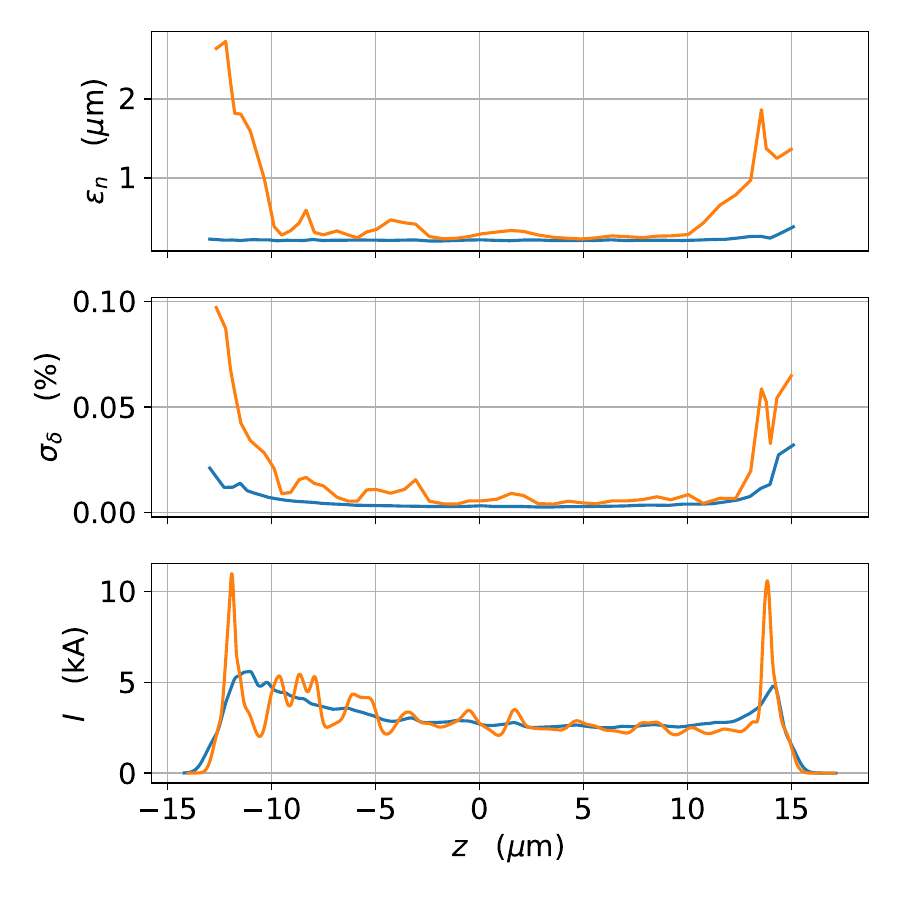}}
		\caption{Slice properties for (a) a Gaussian bunch, and (b) a modelled bunch at the start (blue lines) and end (orange lines) of FEL-2.  Plots show (from top to bottom) the slice normalised horizontal emittance, slice energy spread, and current as a function of longitudinal position within a bunch.} \label{slicepropertiesfel2}
	\end{center}
\end{figure*}

Slice properties within a bunch are important for FEL performance, and give another view of the impact of ISR, CSR and nonlinear effects from transport through the beam spreader.  Figure \ref{slicepropertiesfel2} shows the horizontal emittance, energy spread and current as a function of longitudinal position within a bunch.  In the case of the Gaussian bunch, there is some increase (of order 10\%) in the slice horizontal emittance, but the slice energy spread and slice current are little changed.  There are stronger effects in the case of the modelled bunch, but the largest increases in slice emittance and energy spread occur at the head and tail of the bunch where particles may not make a major contribution to lasing in the undulator.

\begin{figure*}[t]
	\begin{center}
		\subfigure[Gaussian bunch]{\includegraphics[width=0.9\columnwidth, trim={0pt, 0pt, 0pt, 0pt}, clip]{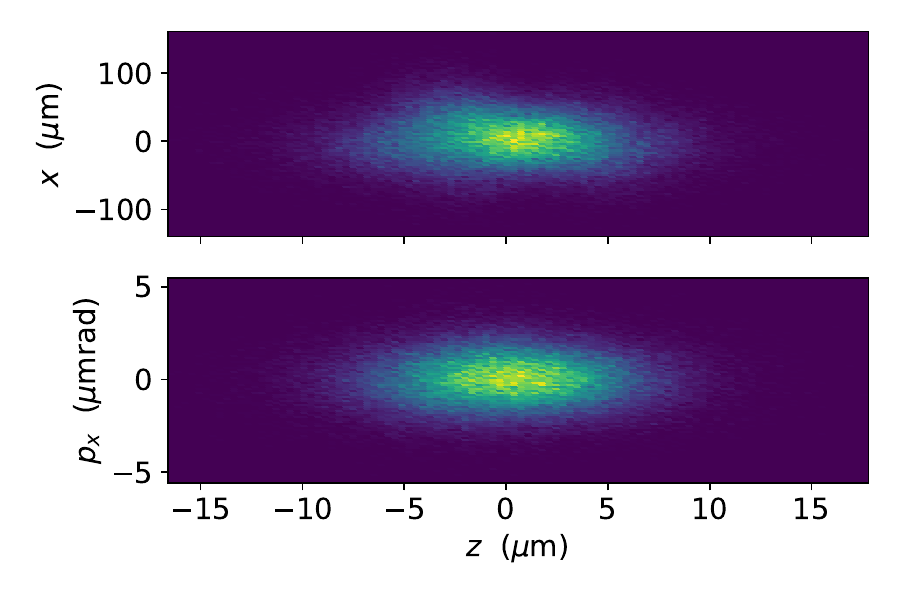}}
        \hspace{0.5cm}
		\subfigure[Modelled bunch]{\includegraphics[width=0.9\columnwidth, trim={0pt, 0pt, 0pt, 0pt}, clip]{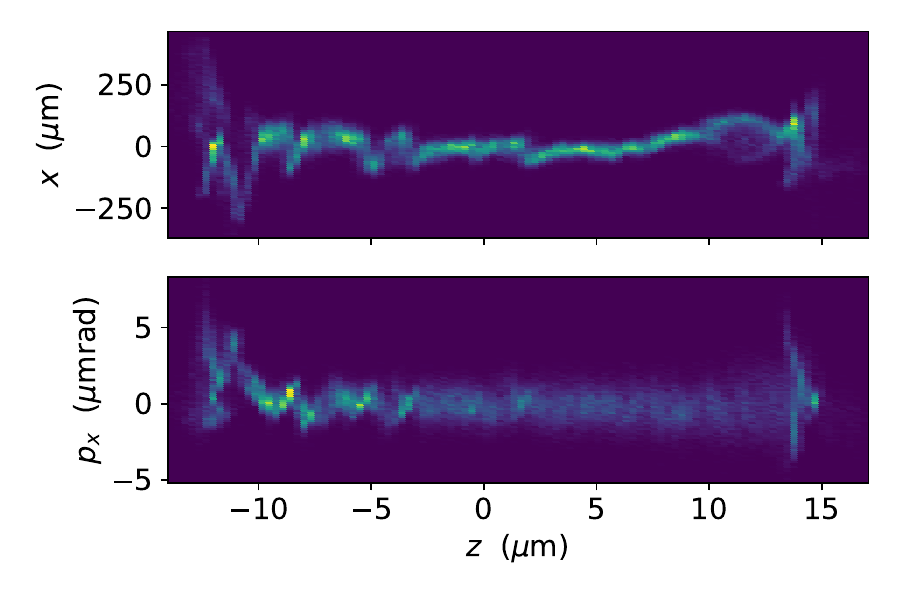}}
		\caption{Phase space projections onto the (top) $x--z$ and (bottom) $p_x--z$ planes at the end of FEL-2 for the (a) Gaussian and (b) modelled initial particle distributions. Transverse kicks from CSR in the dipoles in the beamline would lead to distortion of the bunch distribution in these planes: no correlations on the scale of the bunch length are visible in the case of the Gaussian bunch, showing the effectiveness of the CSR mitigation techniques used in the optics design.  For the modelled bunch distribution, there are some indications of microbunching (which would not be mitigated by the optics design).} \label{beamtiltfel2}
	\end{center}
\end{figure*}

As discussed in section~\ref{sec:csrmodel}, the optics in the beam spreader are tuned so that the CSR `kicks' (changes in horizontal trajectory) from successive dipoles cancel: any residual effects will be visible in a correlation of the horizontal variables $(x, p_x)$ with the longitudinal coordinate $z$.  Figure~\ref{beamtiltfel2} shows projections of the phase space at the end of FEL-2 onto the $x-z$ and $p_x-z$ planes.  The images show little evidence of any transverse deflections from CSR on the scale of the bunch length, though there are again some indications of microbunching in the case of the modelled bunch.  However, the strategy and tuning procedure for cancelling CSR kicks between successive dipoles (which can only mitigate `large scale' effects, and cannot suppress microbunching) appears to be effective.



\begin{figure*}[t]
	\begin{center}
		\subfigure[Gaussian bunch]{\includegraphics[width=0.9\columnwidth, trim={0pt, 0pt, 0pt, 0pt}, clip]{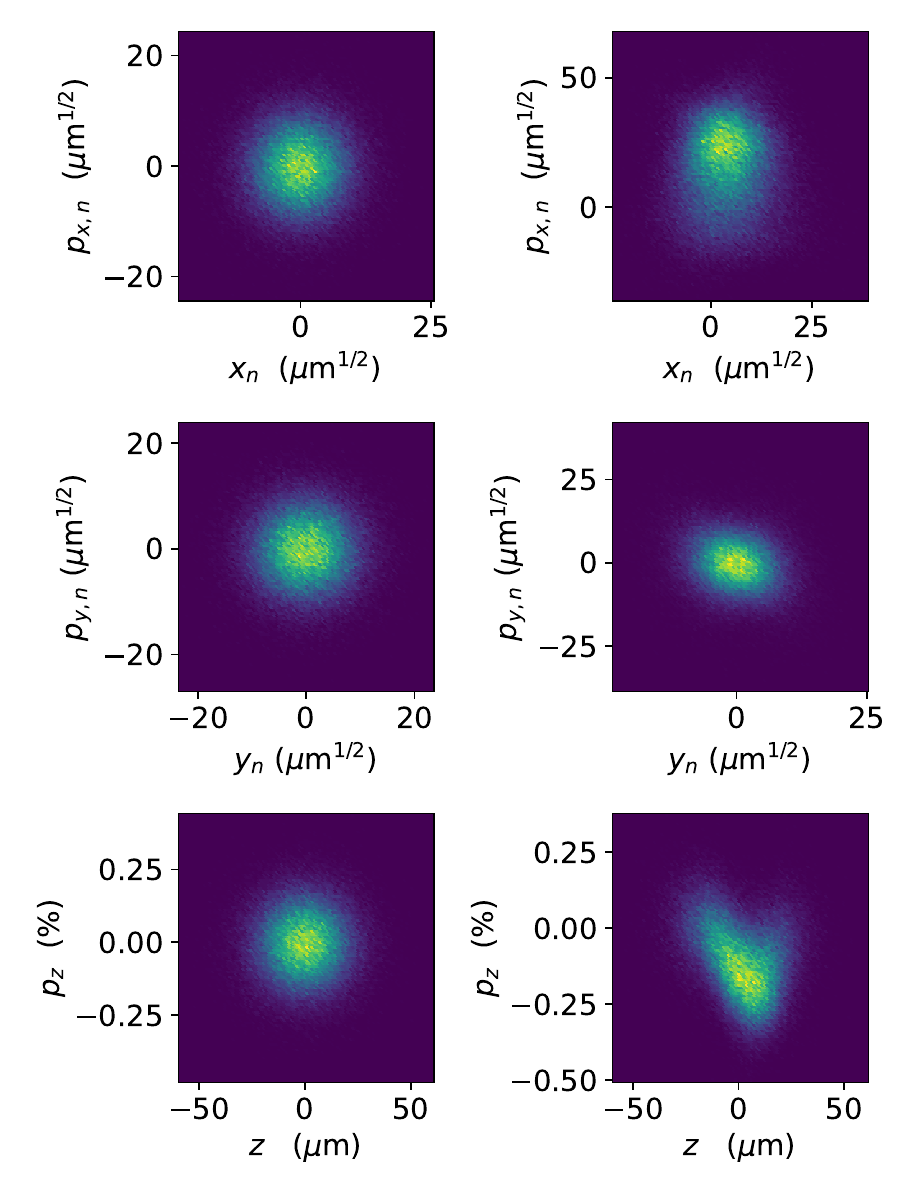}}
        \hspace{0.5cm}
		\subfigure[Modelled bunch]{\includegraphics[width=0.9\columnwidth, trim={0pt, 0pt, 0pt, 0pt}, clip]{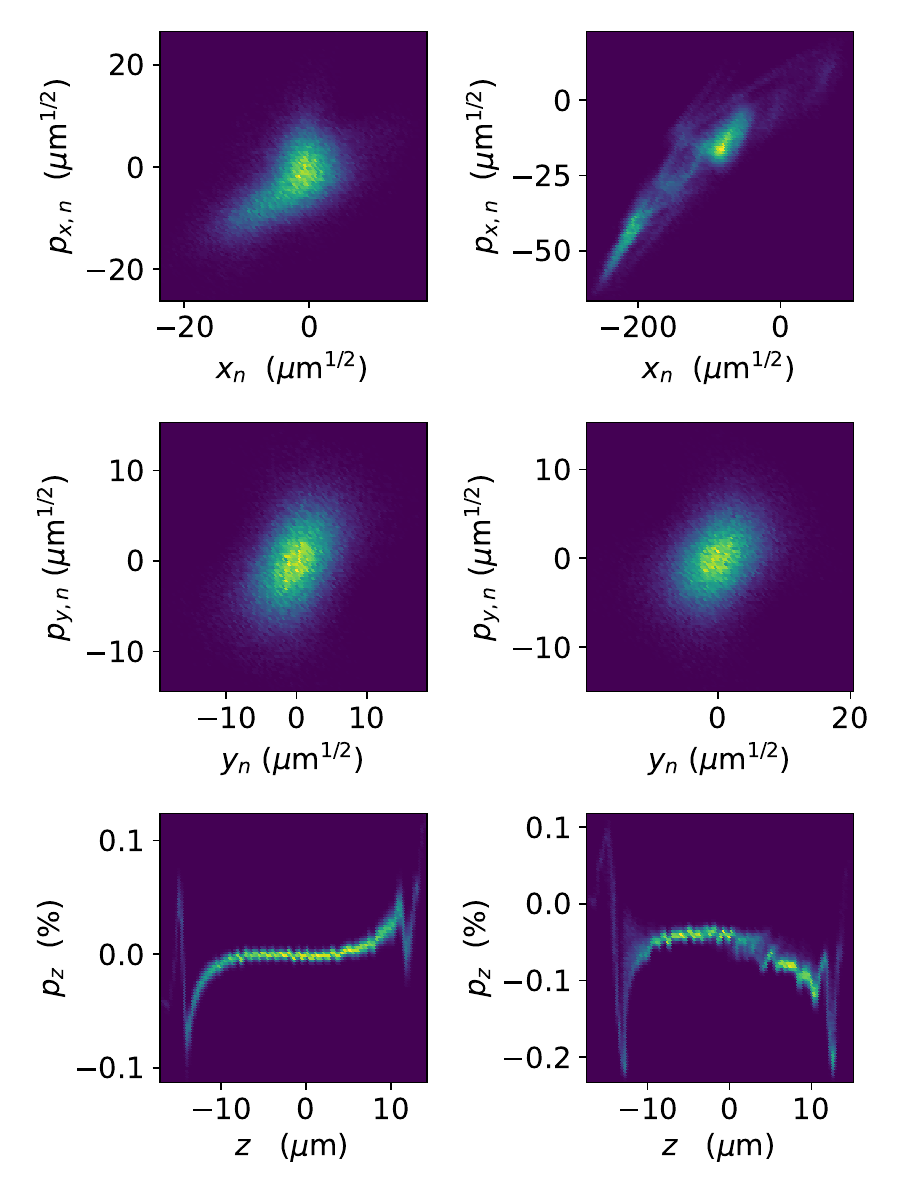}}
		\caption{Phase space for (a) a Gaussian bunch and (b) a modelled bunch in the beamline for FEL-2S.  The plots in the left-hand column in each case shows the phase space at the start of the beamline; the plots in the right-hand column show the phase space at the end of the beamline.  Within each column, plots show (from top to bottom) the horizontal, vertical and longitudinal phase space distributions.  Note that normalised variables are used for the transverse dimensions, so that a bunch correctly matched to the optics would have a circular profile in the plot.} \label{phasespacefel2s}
	\end{center}
\end{figure*}

\begin{figure*}[t]
	\begin{center}
		\subfigure[Gaussian bunch]{\includegraphics[width=0.9\columnwidth, trim={0pt, 0pt, 0pt, 0pt}, clip]{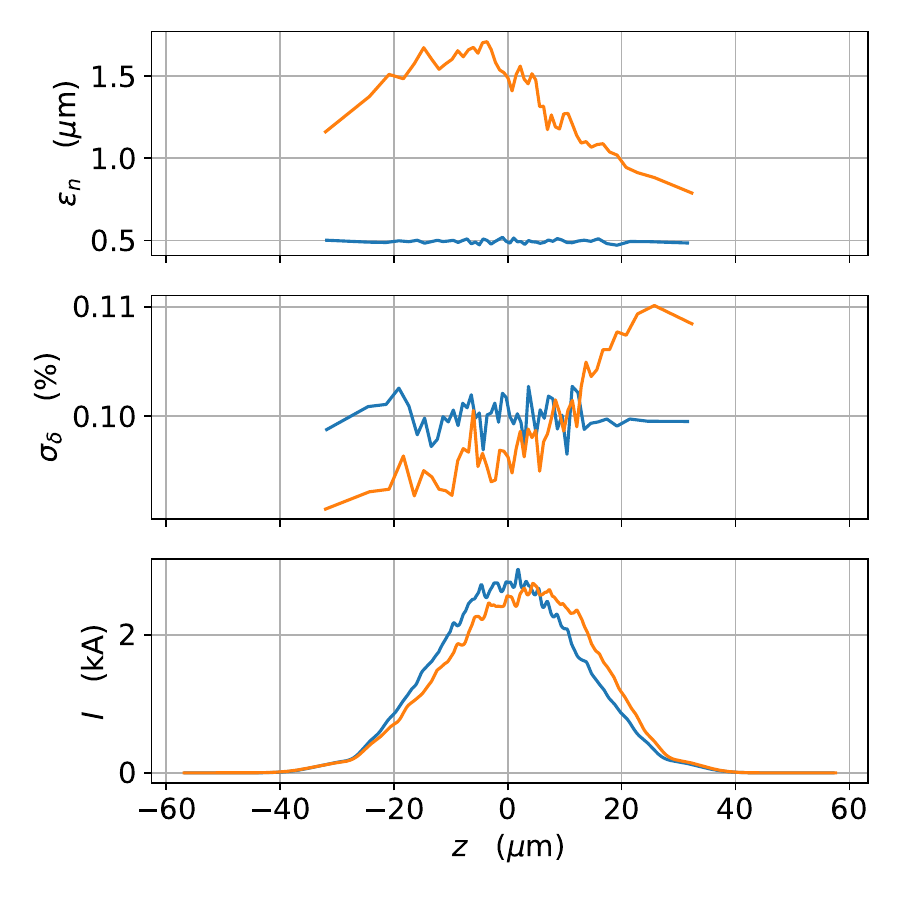}}
        \hspace{0.5cm}
		\subfigure[Modelled bunch]{\includegraphics[width=0.9\columnwidth, trim={0pt, 0pt, 0pt, 0pt}, clip]{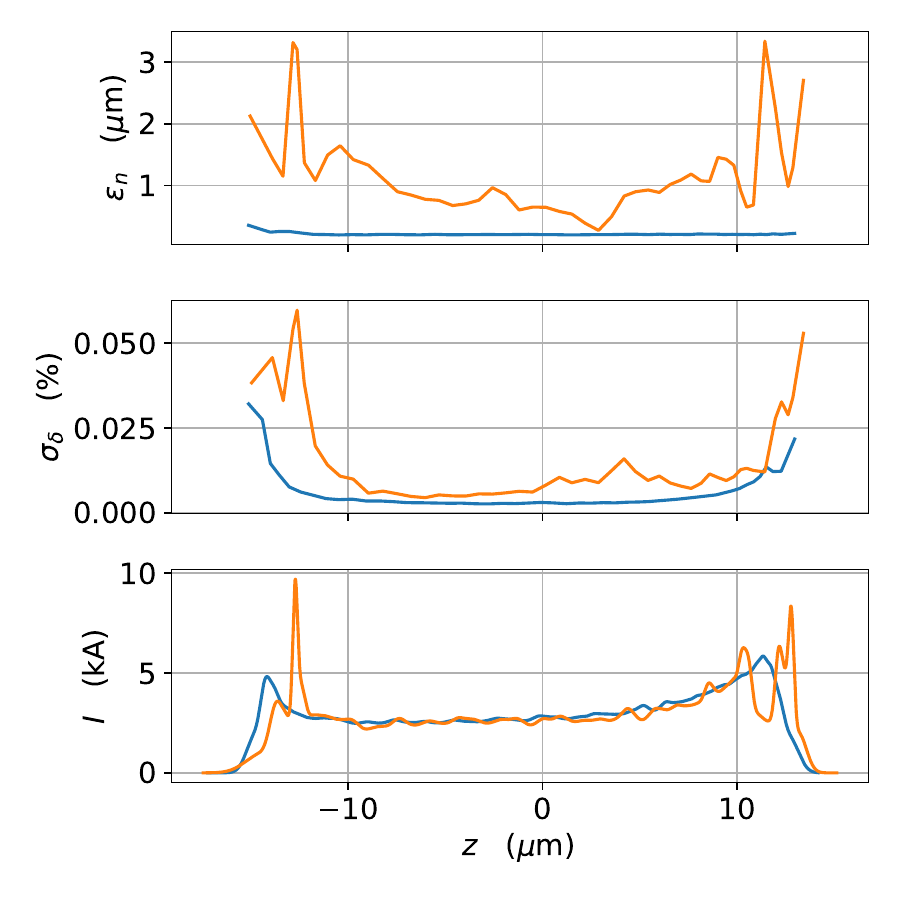}}
		\caption{Slice properties for (a) a Gaussian bunch, and (b) a modelled bunch at the start (blue lines) and end (orange lines) of FEL-2S.  Plots show (from top to bottom) the slice normalised horizontal emittance, slice energy spread, and current as a function of longitudinal position within a bunch.} \label{slicepropertiesfel2s}
	\end{center}
\end{figure*}

\begin{figure*}[t]
	\begin{center}
		\subfigure[Gaussian bunch]{\includegraphics[width=0.9\columnwidth, trim={0pt, 0pt, 0pt, 0pt}, clip]{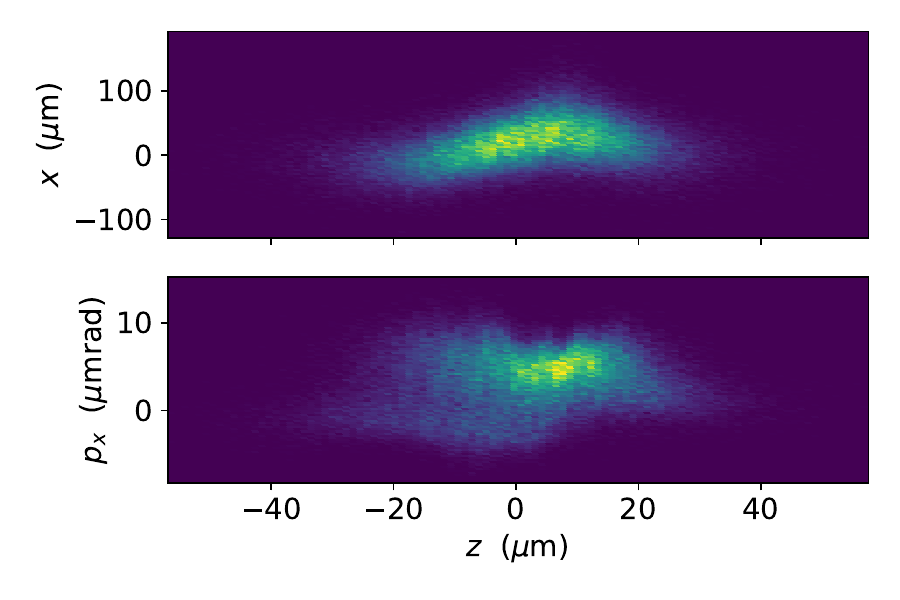}}
        \hspace{0.5cm}
		\subfigure[Modelled bunch]{\includegraphics[width=0.9\columnwidth, trim={0pt, 0pt, 0pt, 0pt}, clip]{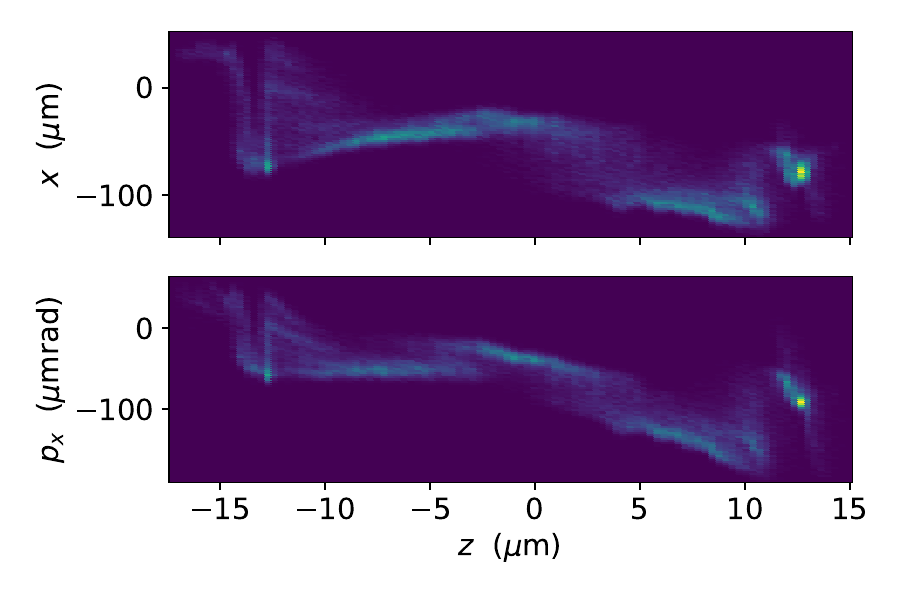}}
		\caption{Phase space projections onto the (top) $x-z$ and (bottom) $p_x-z$ planes at the end of FEL-2S for the (a) Gaussian and (b) modelled initial particle distributions. Some distortion is visible in the distributions in the case of the Gaussian bunch, showing that there are some residual effects from CSR (due to the additional bending in the beamline compared to FEL-2).} \label{beamtiltfel2s}
	\end{center}
\end{figure*}

The beamline for FEL-2S  includes additional bending sections, first for the dogleg separating FEL-2S and FEL-2 (the undulators providing capability for two-colour and X-ray-pump--X-ray-probe operation), and second for a variable path-length adjustment chicane (to allow control over the timing between X-ray pump and X-ray probe bunches).  Figures \ref{phasespacefel2s}, \ref{slicepropertiesfel2s} and \ref{beamtiltfel2s} show the phase space, slice properties and head-tail tilt in the FEL-2S beamline, for comparison with the corresponding plots for FEL-2 (Figs. \ref{phasespacefel2}, \ref{slicepropertiesfel2} and \ref{beamtiltfel2}).  As might be expected from the additional bending, stronger radiation effects are seen in FEL-2S than in FEL-2.  Although it does not appear that the impact of radiation and nonlinear effects would prevent operation of FEL-2S, it would be appropriate to pay particular attention to this beamline when assessing FEL performance.

\begin{figure*}[t]
	\begin{center}
		\subfigure[Gaussian bunch]{\includegraphics[width=0.9\columnwidth, trim={0pt, 0pt, 0pt, 0pt}, clip]{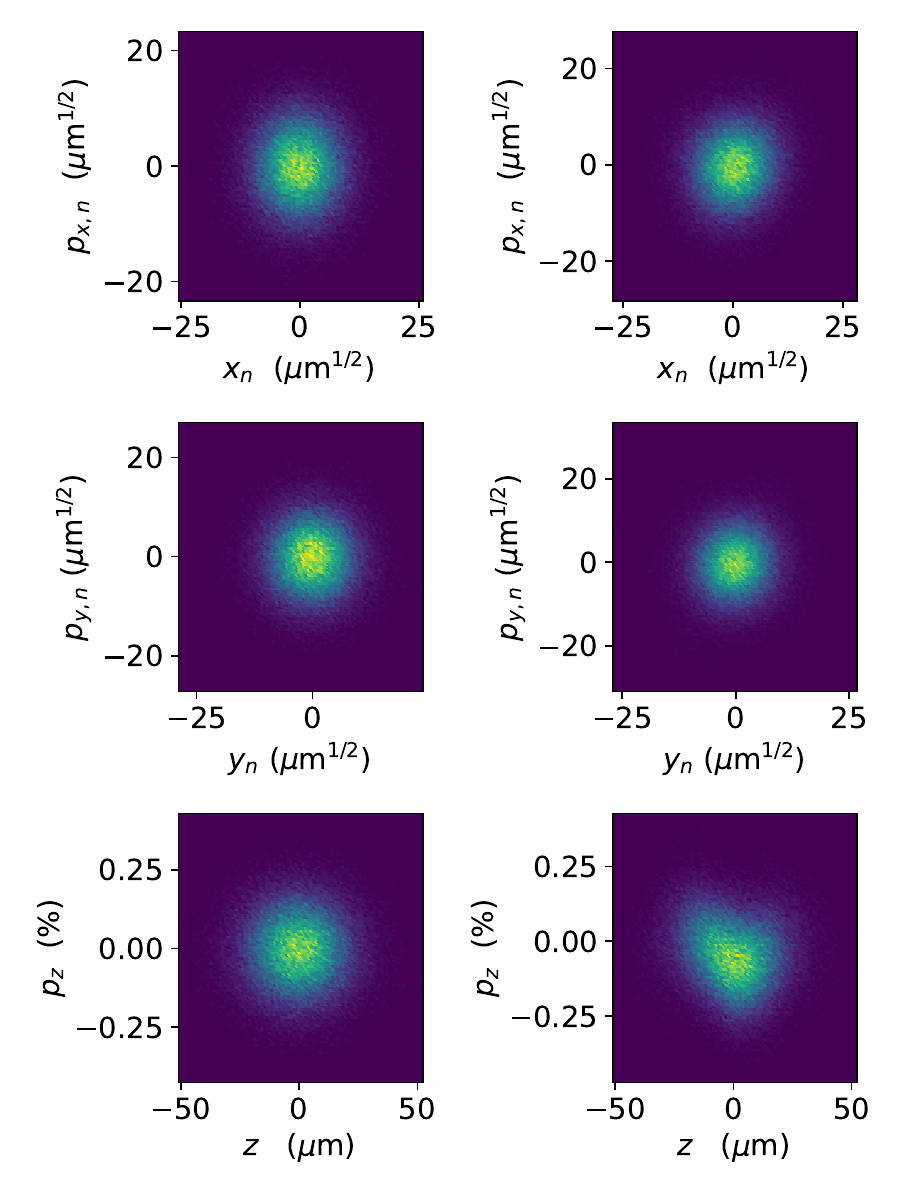}}
        \hspace{0.5cm}
		\subfigure[Modelled bunch]{\includegraphics[width=0.9\columnwidth, trim={0pt, 0pt, 0pt, 0pt}, clip]{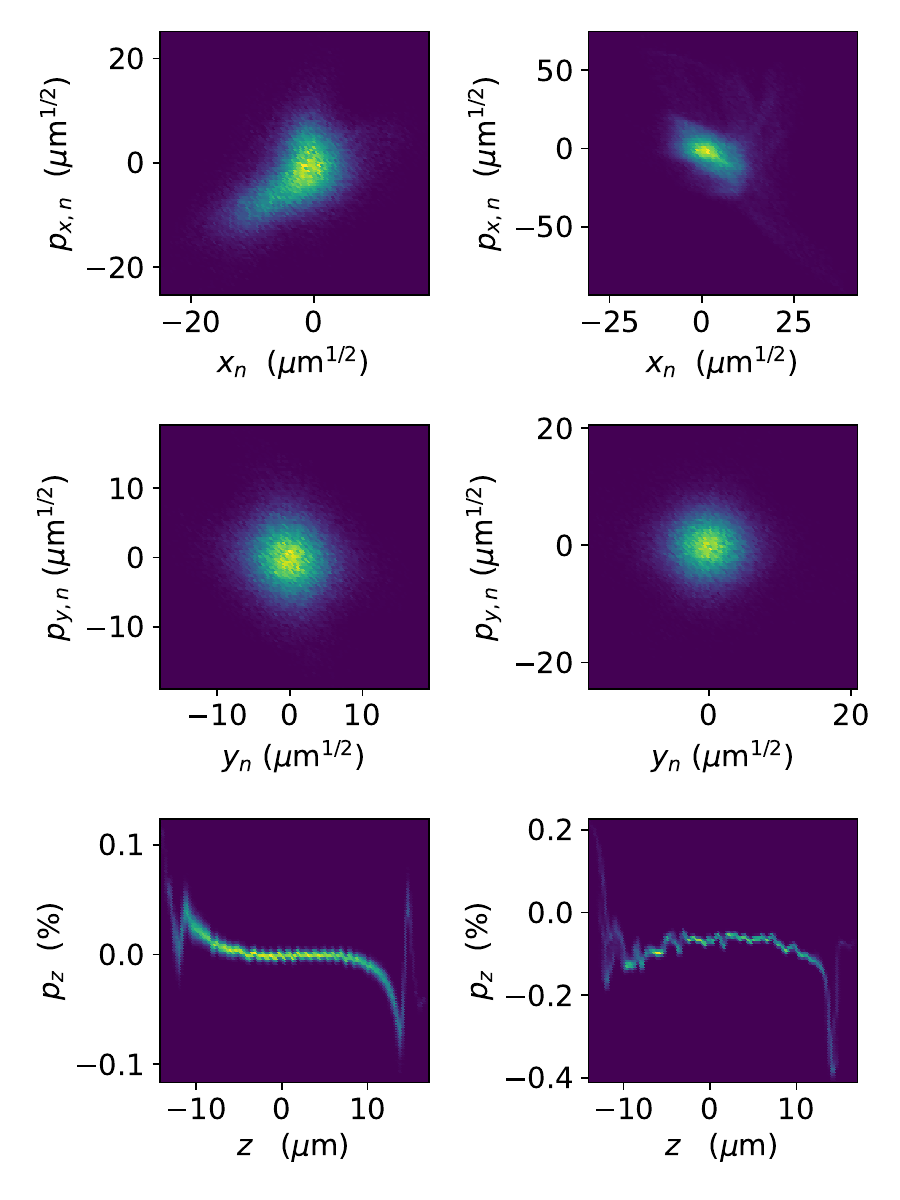}}
		\caption{Phase space for (a) a Gaussian bunch and (b) a modelled bunch in the beamline for FEL-6.  The plots in the left-hand column in each case shows the phase space at the start of the beamline; the plots in the right-hand column show the phase space at the end of the beamline.  Within each column, plots show (from top to bottom) the horizontal, vertical and longitudinal phase space distributions.  Note that normalised variables are used for the transverse dimensions, so that a bunch correctly matched to the optics would have a circular profile in the plot.} \label{phasespacefel6}
	\end{center}
\end{figure*}

\begin{figure*}[t]
	\begin{center}
		\subfigure[Gaussian bunch]{\includegraphics[width=0.9\columnwidth, trim={0pt, 0pt, 0pt, 0pt}, clip]{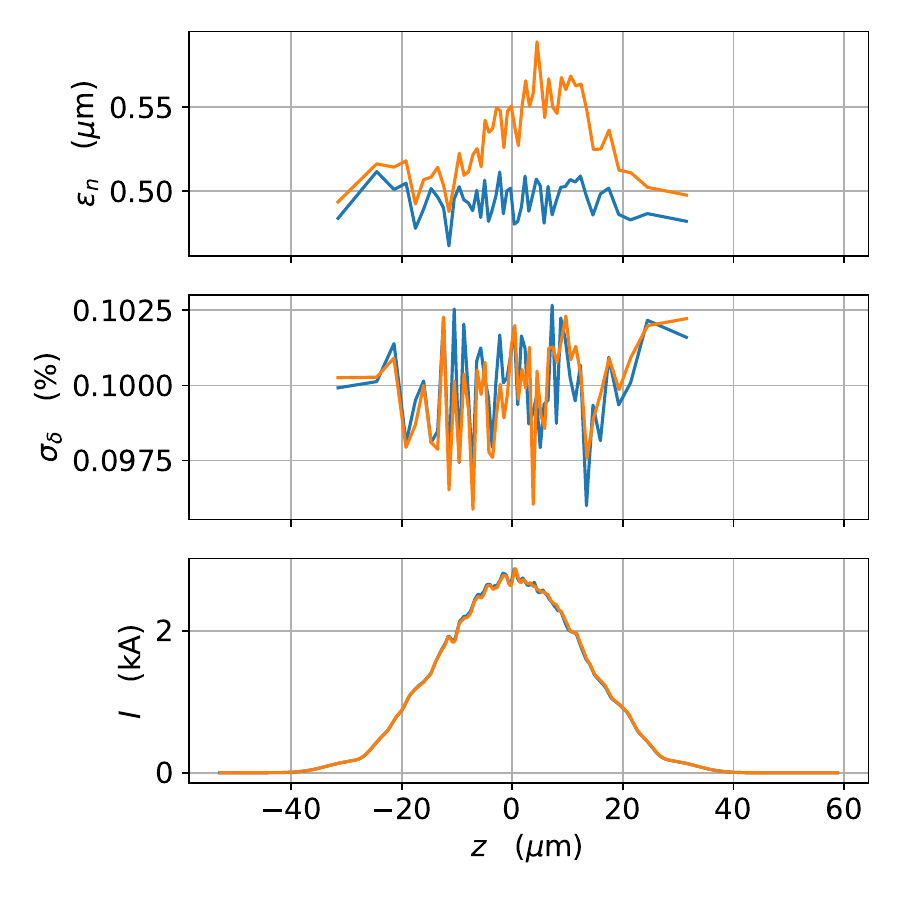}}
        \hspace{0.5cm}
		\subfigure[Modelled bunch]{\includegraphics[width=0.9\columnwidth, trim={0pt, 0pt, 0pt, 0pt}, clip]{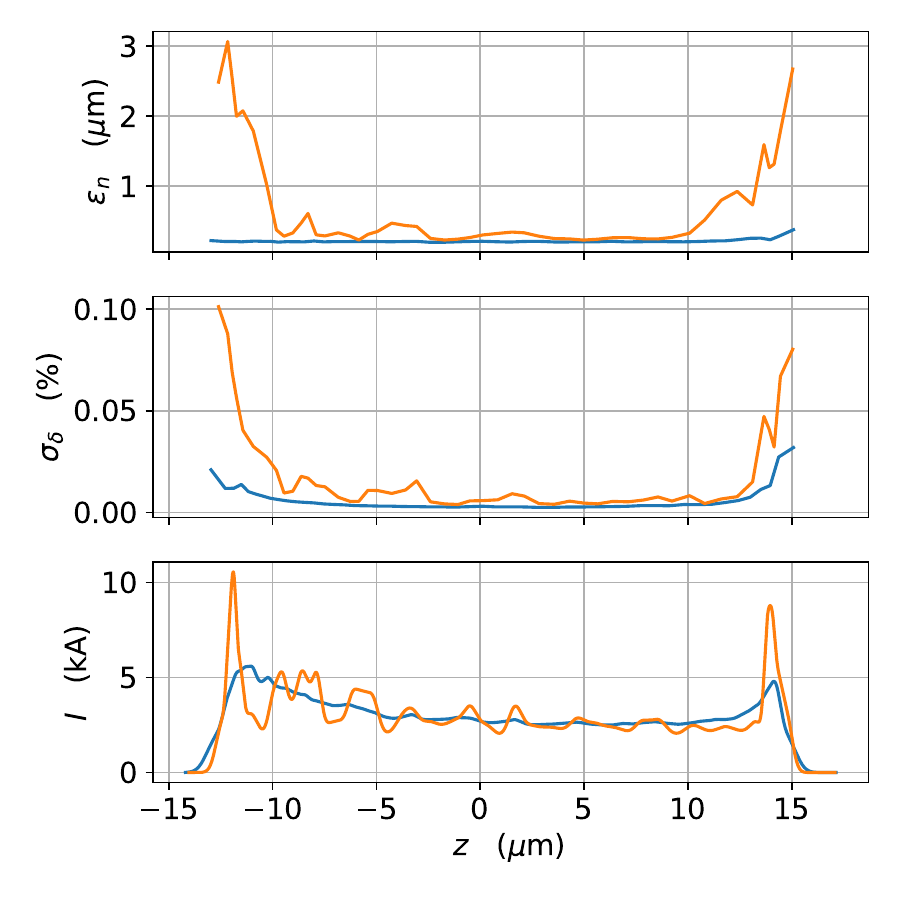}}
		\caption{Slice properties for (a) a Gaussian bunch, and (b) a modelled bunch at the start (blue lines) and end (orange lines) of FEL-6.  Plots show (from top to bottom) the slice normalised horizontal emittance, slice energy spread, and current as a function of longitudinal position within a bunch.} \label{slicepropertiesfel6}
	\end{center}
\end{figure*}

\begin{figure*}[t]
	\begin{center}
		\subfigure[Gaussian bunch]{\includegraphics[width=0.9\columnwidth, trim={0pt, 0pt, 0pt, 0pt}, clip]{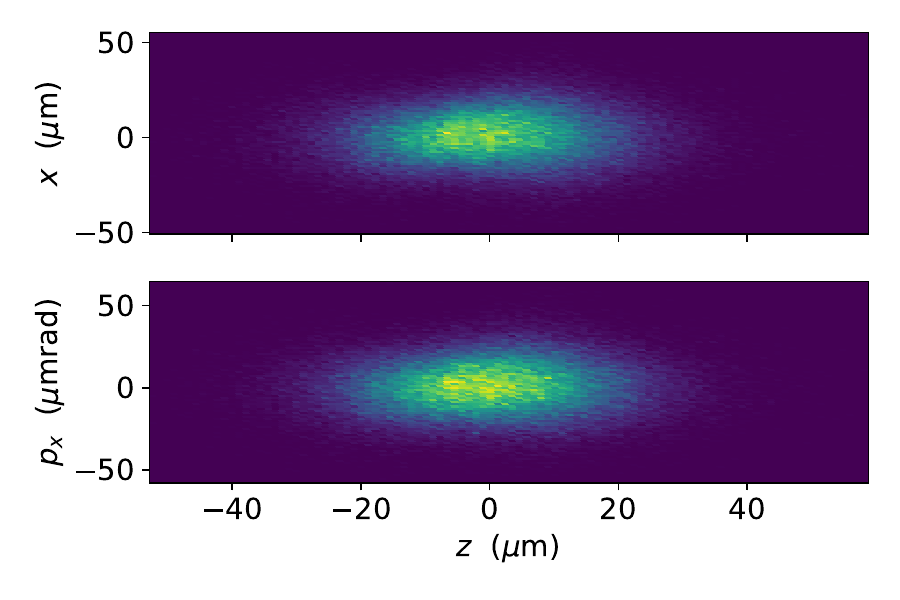}}
        \hspace{0.5cm}
		\subfigure[Modelled bunch]{\includegraphics[width=0.9\columnwidth, trim={0pt, 0pt, 0pt, 0pt}, clip]{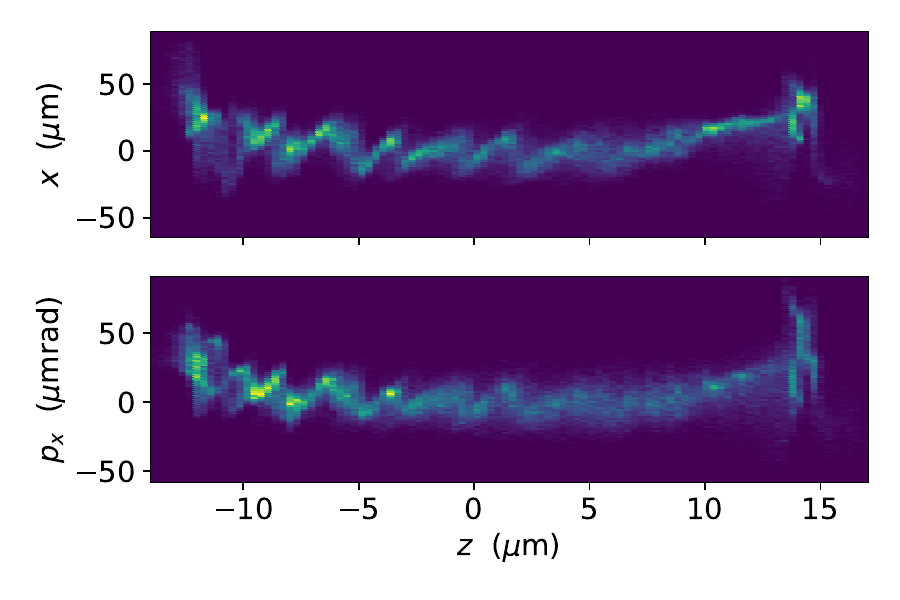}}
		\caption{Phase space projections onto the (top) $x-z$ and (bottom) $p_x-z$ planes at the end of FEL-6 for the (a) Gaussian and (b) modelled initial particle distributions. Results are very similar to those for FEL-2 (see Fig.~\ref{beamtiltfel2}).} \label{beamtiltfel6}
	\end{center}
\end{figure*}

The longest beamline in the UK XFEL beam spreader is the transport line to FEL-6.  Although somewhat longer than the shortest line (including arc sections, FEL-2) the main difference is the inclusion of additional straight transport sections: although this may lead to some increase in chromatic effects, there should not be any significant change in radiation effects.  Figures \ref{phasespacefel6}, \ref{slicepropertiesfel6} and \ref{beamtiltfel6} show the phase space, slice properties and head-tail tilt in the FEL-2S beamline.  Comparison with the corresponding plots for FEL-2 (Figs. \ref{phasespacefel2}, \ref{slicepropertiesfel2} and \ref{beamtiltfel2}) confirms that the bunch properties at the exit of the FEL-6 beamline are very similar to those at the exit of the FEL-2 beamline, for both the Gaussian and the modelled initial distributions.

\section{Summary and Conclusions\label{sec:conclusions}}

Beam distribution systems for high rep-rate, high-power X-ray FELs often have demanding requirements in terms of FEL capacity and performance, and flexibility for different operating modes.  Radiation and nonlinear effects can degrade beam quality, significantly impacting FEL performance.  The need to direct closely-spaced bunches to different undulator lines for simultaneous X-ray beamline operation places challenging demands on  technologies for bunch separation components.  The current design for the UK XFEL beam spreader uses a range of strategies to meet the performance specifications.  A modular approach to the lattice and optics designs greatly simplifies the initial stages of the design and provides significant flexibility in adapting to different layouts, in response to changes in the overall machine design.  Transverse deflecting cavities are used where appropriate for directing bunches to different beamlines.  Capability for two-colour and X-ray-pump--X-ray-pulse operation is provided by two adjacent beamlines, with transverse separation \SI{3}{\metre} (compared to \SI{8}{\metre} for the separation between other beamlines), and with a variable path-length adjustment chicane to control the timing between pulses from the adjacent undulators.  Finally, optics are tuned to mitigate CSR effects on the scale of the bunch length.  Tracking studies show that the design strategies used in the beam spreader should be effective in preserving beam quality from the exit of the bunch compressor to the entrance to each of the undulator lines.

Further work is needed to assess sensitivity to a range of errors, so as to set tolerances on component alignment, magnetic field strengths (and field quality), timing for pulsed components (such as kickers), and RF field amplitude and phase in transverse deflecting cavities.  Simulations are needed to characterise performance under realistic operational conditions, and to determine diagnostics requirements and tuning procedures.  Perhaps most importantly, the results from beam spreader simulations should be used together with FEL simulations to assess performance in terms of the X-ray output.

\section{Acknowledgements}\label{sec:acknowledgements}
The authors would like to thank Simona Bettoni (Paul Scherrer Institute) for helpful advice and comments.  This work was supported by the UKRI Science and Technology Facilities Council through a grant to the Cockcroft Institute.

\clearpage

\bibliographystyle{unsrtnat} 
\bibliography{bibliography}

\end{document}